%% file: main.tex
\documentclass[11pt,a4paper]{article}
\usepackage[margin=2.6cm]{geometry}
\usepackage{amsmath,amssymb,amsthm}
\usepackage{booktabs}
\usepackage{tikz}
\usepackage[hidelinks]{hyperref}
\usepackage{url}
\usepackage[capitalise,noabbrev]{cleveref}

\newtheorem{theorem}{Theorem}
\newtheorem{lemma}[theorem]{Lemma}
\newtheorem{proposition}[theorem]{Proposition}
\newtheorem{corollary}[theorem]{Corollary}
\theoremstyle{definition}
\newtheorem{definition}[theorem]{Definition}
\theoremstyle{remark}
\newtheorem{remark}[theorem]{Remark}

\newcommand{\U}{U}
\newcommand{\g}{g}

\title{A three-comparator step for selection networks\\ and the optimality of the median networks\\ on 12 and 13 inputs}
\author{Marcos Vin\'{\i}cius Silva Oliveira\\[2pt]{\normalsize Netpreme, Santa Clara, USA}\\[1pt]{\normalsize\texttt{marcos@netpreme.com}}}
\date{January 2027}

\begin{document}
\maketitle

\begin{abstract}
A selection network places the $t$ largest of $n$ inputs on $t$ fixed lines.
We prove that for $4\le t\le n-4$ some input meets at least three comparators
when it is the smallest or when it is the largest. Thus the minimum size satisfies
$\U_t(n)\ge\min\{\U_t(n-1),\U_{t-1}(n-1)\}+3$.
For networks selecting both the $t_1$ largest and the $t_2$ largest inputs,
where $1\le t_1\le t_2\le n-1$, it suffices that $t_1\le n-4$ and $t_2\ge4$.
We give a direct proof and formalise the two-sided lemma in Lean~4.

Median networks on 10, 11, 12 and 13 inputs need exactly 22, 25, 29 and 32
comparators, respectively. Martino independently established the single-rank
step and the 11-input result earlier. His certified bounds also imply the
10-input result. We find $6\,022$ equivalence classes of optimal 11-input
median networks. To prove the 13-input bound, we rule out a 28-comparator network on 12 inputs
that selects both the five largest and the six largest values. We enumerate the eight-line bases directly. At each subsequent step we
prove that every candidate has a minimum or maximum path of length three
whose deletion leaves an optimal smaller selector. Reversing these deletions
gives a complete enumeration by insertion.
Two implementations agree on the exhaustive enumeration. Three other lower
bounds have independently checked certificates.

We obtain $\U_5(10)=20$, $\U_5(11)=23$, $\U_5(12)=\U_6(12)=26$,
$\U_5(13)=\U_4(13)=29$ and $\U_5(14)=\U_4(14)=32$.
We prove $\U_t(n)\ge3n-11$ for $t\ge4$ and $n\ge2t$ and determine all
minimum sizes for two-sided selection on up to 10 inputs.
\end{abstract}

\section{Introduction}

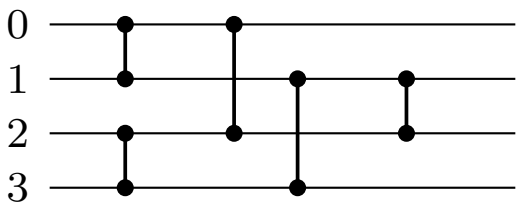
\begin{figure}[ht]
\centering
\input{fig_sort4}
\caption{Knuth diagram of a sorting network with four lines and five comparators.
Each horizontal line carries one value from left to right; two dots connected by a
vertical line represent a comparator, which places the smaller of its two values on the
upper line. Comparators drawn in the same column do not overlap and can operate at the
same time.}
\label{fig:sort4}
\end{figure}

Sorting networks consist of several instances of a single module, the
\emph{compare-exchange module}, which has two inputs and two outputs and places
the smaller of its two input values on one output and the larger on the
other~\cite[Section~5.3.4]{knuth3}. From now on we use the term \emph{comparator} for this
module; the two terms are interchangeable. A \emph{comparator network} is a fixed series
of compare-exchange operations acting on $n$ lines. The series of operations does not
depend on the data, i.e.\ the network is \emph{data-oblivious}: the same comparisons are
performed for every input. A \emph{sorting network} is a
comparator network that sorts every input. \Cref{fig:sort4} shows the so-called Knuth
diagram~\cite{knuth3} of the smallest sorting network for four inputs. The diagrams in this
paper are drawn in the style of the SNpy package~\cite{snpy}: the smaller value goes to
the upper line, as in~\cite{knuth3}. Any network given in this paper can be pasted into
the SNpy web page, which draws it and checks it on all zero-one inputs.

In 1964, Batcher discovered the merge-exchange sorting algorithm, the first systematic
sorting method based on simultaneous disjoint comparisons~\cite[p.~111]{knuth73}, and in
1968 he published the first systematic method to generate merging networks, which sort
$n$ values in $O((\log n)^2)$ parallel steps~\cite{batcher}. In 1983, Ajtai, Koml\'os and
Szemer\'edi described networks with $O(\log n)$ steps~\cite{aks}, but with a constant so
large that the Batcher networks remain the fastest in
practice~\cite{baddar,baddar2009}. Because comparators acting on disjoint lines can
operate at the same time, sorting networks are particularly suitable for hardware
implementation, where each comparator is a small circuit and the delay is proportional
to the number of steps and not to the number of
comparators~\cite{batcher,baddar,oliveira}. They are also used in vectorised software
and in median filters for image processing~\cite{smith,adams}.

Two figures of merit are usually considered: the number of comparators, called the
\emph{size}, and the number of parallel steps, called the \emph{depth} or delay. This
paper is about size. The least size of a sorting
network has long been known up to 12 inputs~\cite{floydknuth,codish,harder}. Tomar~\cite{tomarsort} reports
exact sizes of $45$, $51$, $56$ and $60$ for $13$ through $16$ inputs, respectively.
For $14$ and $15$ inputs he reports partial rebuilds of the public Lean sources
and no second check of the complete proofs. A list of the
best networks known for up to 64 inputs is maintained by Dobbelaere~\cite{dobbelaere}.

Often less than a full sort is needed. A \emph{selection network} only has to move the
$t$ largest inputs to $t$ fixed lines, in any order; for $t = n/2$ it is called a
\emph{halver}. A \emph{median network} only has to deliver the median: one fixed
line, chosen in advance, must hold the median of the inputs at the end, whatever the
input order was, while the other lines may hold the remaining values in any order. For
an even number of inputs there are two middle values, and the network must bring them to
two fixed lines. Such networks are
smaller than sorting networks, and their least sizes are known in even fewer cases.
Knuth writes $\hat U_t(n)$ for the least size of a network that selects the $t$ largest
of $n$~\cite[Section 5.3.4]{knuth3}; we write $\U_t(n)$. It is known that $\U_1(n) = n-1$
and $\U_2(n) = 2n-4$~\cite{knuth3}; Alekseev~\cite{alekseev} proved
$\U_t(n) \ge (n-t)\lceil \lg(t+1) \rceil$; Yao~\cite{yao} determined $\U_3(n)$ up to a small additive gap;
and recently Tomar~\cite{tomar} obtained the exact values of $\U_3(n)$ for $n \le 18$ and
of $\U_4(n) = 3n-10$ for $6 \le n \le 12$, together with the lower bound $\U_4(n) \ge 3n - 11$ for $n\ge5$
and the step $\U_t(n) \ge \U_t(n-1) + 2$. For median networks, Dobbelaere's
second list~\cite{dobbelaere} records the best sizes known for 3 to 64 inputs and
credits Smith~\cite{smith} for 9 inputs and Martino~\cite{martino} for 10 and 11. A recent report~\cite{gsi} tabulates the least sizes of networks that
deliver the value of one rank, the $t$ largest, or the two middle values, for 3 to 9
inputs, among them the median of 9 inputs.

The results of this paper were obtained independently of the following work. While a
draft of this paper was being reviewed, B.~Dobbelaere shared with us a report by
Martino~\cite{martino}, made public about three weeks before our results, which we had
not seen. It proves, with a formal proof in Lean, that a network delivering the median of
11 inputs needs 25 comparators, and its argument contains the three-comparator step of
our Theorem~\ref{thm:lemma} for networks that deliver one value of fixed rank, when one
of the two relevant weights $s$ satisfies $\min(s,n-s)\ge4$. Its table of certified
bounds also contains the bound 22 for the fifth smallest of 10 inputs, which implies that
the median network for 10 inputs with 22 comparators is optimal. For these points, namely
the three-comparator step in the case of one rank and the medians of 10 and 11 inputs,
the priority is Martino's. The step for networks that select the $t$ largest, with its
consequences for halvers and for $\U_4$ and $\U_5$, the general two-sided form
(Theorem~\ref{thm:general}), whose condition no longer asks for four inputs on each side
of one and the same $t$, the tables of Section~\ref{sec:tables}, and the median of 12
inputs are not in~\cite{martino}; they are contributions of this paper.

\paragraph{Results.}
The lower bounds just quoted for selection rest on one idea: feed a value that is
smaller than all others into a network, follow it, and delete the comparators it meets;
what is left is a selection network for one input fewer. If some input meets $k$
comparators, the network has at least $k$ comparators more than the optimum for $n-1$
inputs. Tomar notes that from the smallest value alone one cannot get more than
$k = 2$ when $t \ge 4$~\cite[Remark 4.2]{tomar}. Our starting point is that the smallest
and the largest value \emph{together} do give $k = 3$:

\begin{theorem}[three-comparator lemma]\label{thm:lemma}
Let $4 \le t \le n-4$. In every network that selects the $t$ largest of $n$ inputs there
is an input line $x$ such that the value entering on $x$ meets at least three
comparators when it is the smallest of all inputs, or meets at least three comparators
when it is the largest of all inputs.
\end{theorem}

\begin{corollary}\label{cor:step}
For $4 \le t \le n-4$: \quad $\U_t(n) \ge \min\{\U_t(n-1),\, \U_{t-1}(n-1)\} + 3$.
\end{corollary}

Theorem~\ref{thm:lemma} is proved in Section~\ref{sec:lemma} in a more general form
(Theorem~\ref{thm:general}), for networks that are selection networks for two values
$t_1 \le t_2$ at once. There the condition becomes weaker: $t_1 \le n-4$ and $t_2 \ge 4$
suffice, so neither value needs four inputs on each side. This general form is, to our
knowledge, new; it is a result of this paper and is not contained in the earlier
statements for a single $t$. Median networks are of this kind
(Proposition~\ref{prop:median}), and this gives our first application.

\begin{theorem}\label{thm:median}
A median network needs at least $22$ comparators for $10$ inputs, $25$ for $11$ inputs
and $29$ for $12$ inputs. Networks of these sizes are known~\cite{dobbelaere}, so these
values are exact. For $13$ inputs a median network needs exactly $32$ comparators.
\end{theorem}

For even $n$ we follow the convention of~\cite{dobbelaere}: the two middle values must
end on two fixed lines, in either order.

\begin{theorem}\label{thm:selection}
$\U_5(10) = 20$, $\U_5(11) = 23$, $\U_5(12) = \U_6(12) = 26$, $\U_5(13) = 29$ and
$\U_5(14) = 32$.
In particular the least size of a halver is $20$ for $10$ inputs and $26$ for $12$ inputs.
Moreover $\U_4(13) = 29$ and $\U_4(14) = 32$.
\end{theorem}

\begin{corollary}\label{cor:linear}
$\U_t(n) \ge 3n - 11$ for all $t \ge 4$ and $n \ge 2t$.
\end{corollary}

Corollary~\ref{cor:linear} has to be compared with the bounds
of~\cite{alekseev} and of~\cite[Section~5]{tomar}, which grow like $n \lg t$ and are
therefore stronger when $n$ or $t$ is large. For $t = 5$, for instance,
\cite[Corollary D]{tomar} reads $\U_5(n) \ge 3n - 14 + \lceil \lg \lceil n/5 \rceil \rceil$,
which is $3n-13$ at $n = 10$, equals $3n - 11$ for $21 \le n \le 40$ and exceeds it from
$n = 41$ on. Corollary~\ref{cor:linear} improves on all these bounds for
$2t \le n \le 4t$ when $t = 5, 6, 7$, for $2t \le n \le 2t+2$ when $8 \le t \le 15$, and
for $n = 2t$ when $t = 16, 17, 18$; in particular for halvers on $10 \le n \le 36$ inputs.
Outside this range Corollary~\ref{cor:step} can still be applied on top of the earlier
bounds: for example $\U_t(2t) \ge \U_{t-1}(2t-1) + 3$ for every $t \ge 4$, since
$\U_t(2t-1) = \U_{t-1}(2t-1)$.

The lower bounds in Theorem~\ref{thm:selection} for $\U_5$ and $\U_6$ follow by hand
from Corollary~\ref{cor:step} and the values of $\U_4$ in~\cite{tomar} (for $\U_5(14)$,
from our value of $\U_4(13)$). The matching
networks, the values $\U_4(13)$ and $\U_4(14)$, and the base cases of
Theorem~\ref{thm:median} come from computer searches, and so does the value for $13$
inputs in Theorem~\ref{thm:median}. In \Cref{sec:insertion} we enumerate the
eight-line bases directly. At each subsequent step we prove that every candidate has
an extreme path of length three whose deletion leaves an optimal smaller selector.
Reversing these deletions gives complete lists up to equivalence, including
$6\,022$ classes of optimal median networks on $11$ inputs.

\paragraph{Organisation.}
\Cref{sec:defs} introduces selection networks, median networks, the zero-one principle and
the deletion argument on which all the lower bounds rest. \Cref{sec:lemma} proves the
three-comparator lemma. \Cref{sec:selection,sec:median} derive the results on selection
and median networks, respectively. \Cref{sec:search} describes the computer searches, the
argument for their correctness, and the certificates they produce. \Cref{sec:tables}
presents the exact sizes of all the networks that select on two sides for up to 10
inputs. \Cref{sec:insertion} applies the insertion method to the median of $13$
inputs. Finally, \Cref{sec:open} presents a summary and the cases that remain open.

\section{Definitions and known facts}\label{sec:defs}

\paragraph{Networks.} The lines are numbered $0, \dots, n-1$. A comparator is
written $i{:}j$, where $i < j$ are the two lines it connects. It compares the values on
these two lines and exchanges them if necessary, so that afterwards line $i$ holds the
smaller and line $j$ the larger of the two. A network is a sequence of comparators; its \emph{size} is their number.
Inputs are $n$ distinct values. It is convenient to allow also comparators that put the
smaller value on the higher line; every network with such comparators can be turned into
one without them, of the same size, by renumbering lines from left to right~\cite[exercise 5.3.4--16]{knuth3}.
All statements below are invariant under this change.
The symbol $\square$ marks the end of a proof.

\begin{definition}
A network is a \emph{$(t,n)$-selector} if there is a set of $t$ lines that, for every
input, ends up holding the $t$ largest values, in any order. $\U_t(n)$ is the least size
of a $(t,n)$-selector.
\end{definition}

Reversing the order of the values turns a $(t,n)$-selector into an $(n-t,n)$-selector of
the same size, so $\U_t(n) = \U_{n-t}(n)$.

\begin{definition}\label{def:two}
Let $0 \le t_1 \le t_2 \le n$. A network is a \emph{$(t_1,t_2,n)$-selector} if it is a
$(t_1,n)$-selector and a $(t_2,n)$-selector. $\g(n;t_1,t_2)$ is the least size of such a
network. Selecting zero or all $n$ values imposes no condition, so
$\U_0(n)=\U_n(n)=0$. Repeated requirements count only once. Thus
$\g(n;0,t)=\g(n;t,n)=\g(n;t,t)=\U_t(n)$, including $t=0,n$.
\end{definition}

In a $(t_1,t_2,n)$-selector the lines fall into three fixed groups: $t_1$ lines that
receive the $t_1$ largest values, $n - t_2$ lines that receive the $n-t_2$ smallest, and
$t_2 - t_1$ lines in between. By the same reversal, $\g(n;t_1,t_2) = \g(n;n-t_2,n-t_1)$.

\paragraph{The zero-one principle.} A network sorts all inputs if it sorts all inputs
consisting of zeros and ones~\cite[Theorem Z]{knuth3}. The same argument shows that a
network is a $(t,n)$-selector if and only if it maps all zero-one inputs with exactly $t$
ones to one and the same vector. So a selector is checked on $\binom{n}{t}$ inputs, and a
$(t_1,t_2,n)$-selector with $t_1<t_2$ on $\binom{n}{t_1} + \binom{n}{t_2}$.

\paragraph{Median networks.} For odd $n = 2m+1$ a \emph{median network} puts the median
on a fixed line. For even $n = 2m$ it puts the two middle values on two fixed lines, in
either order~\cite{dobbelaere}.

\begin{proposition}\label{prop:median}
A median network on $2m+1$ lines is an $(m, m+1, 2m+1)$-selector, and a median network
on $2m$ lines is an $(m-1, m+1, 2m)$-selector. Conversely, such selectors are median
networks.
\end{proposition}

\begin{proof}
Take two inputs that differ by exchanging the two values of adjacent ranks $r$ and
$r+1$, and run the network on both. Since no other value lies
between the two, every comparator at which they do not meet each other acts in the same
way in both runs, so the two runs are the same up to the exchange; when they meet, the two runs
become identical. Hence at the end every line holds, in the two runs, values whose
ranks differ by at most one. Every input can be reached from every other by such
exchanges. A line other than the median line never holds the median, and the rank of
its content changes by at most one at a time, so its content is always above or always
below the median. For $n = 2m$ replace ``the median'' by ``one of the two middle
values''. Counting lines gives the group sizes. The converse is immediate.
\end{proof}

So the least size of a median network is $\g(2m+1;m,m+1)$ for odd and $\g(2m;m-1,m+1)$
for even numbers of inputs.

\paragraph{Paths and deletion.}
Let $x$ be an input line of a network. Feed a value on $x$ that is smaller than all
other inputs. At every comparator it meets it leaves on the output for the smaller
value, whatever the other inputs are, so the comparators it meets depend on the network
only. We call them the \emph{minimum path} of $x$. The \emph{maximum path} of $x$ is
defined in the same way with a value larger than all others.

\begin{lemma}[deletion]\label{lem:deletion}
Let $N$ be a $(t_1,t_2,n)$-selector of size $s$, where $1\le t_1\le t_2\le n-1$.
If the minimum path of some input has $k$ comparators, then there is a
$(t_1,t_2,n-1)$-selector of size $s-k$. If the maximum path of some input has $k$
comparators, then there is a $(t_1-1,t_2-1,n-1)$-selector of size $s-k$. For $t_2=n-1$ the first conclusion requires only selection of the
$t_1$ largest remaining values. For $t_1=1$ the second requires only selection
of the $t_2-1$ largest. Either requirement can be vacuous by Definition~\ref{def:two}.
\end{lemma}

\begin{proof}
Let $x$ be the input in the first statement. Fix its value to be smaller than all others. At each comparator on the minimum
path the other value passes on unchanged to the output for the larger value. Deleting
these comparators and the line pieces carrying the small value leaves a network on
$n-1$ lines that does to the other $n-1$ values exactly what $N$ does. The small value
ends on a line that is not among the top $t_2$, so the top $t_1$ and top $t_2$ of the
remaining values end on the same fixed lines as before. The second statement is the
mirror image; the large value ends among the top $t_1$ lines.
\end{proof}

This argument is classical. For sorting networks it gives
$S(n) \ge S(n-1) + \lceil \lg n \rceil$~\cite{vanvoorhis}; for selection it is the source
of the step $\U_t(n) \ge \U_t(n-1) + 2$ in~\cite{tomar}.

\section{The three-comparator lemma}\label{sec:lemma}

\begin{theorem}\label{thm:general}
Let $1 \le t_1 \le t_2 \le n-1$ with $t_1 \le n-4$ and $t_2 \ge 4$, and let $N$ be a
network on $n$ lines that is a $(t_1,n)$-selector and a $(t_2,n)$-selector. Then some
input of $N$ has a minimum path or a maximum path with at least three comparators.
\end{theorem}

Theorem~\ref{thm:lemma} is the case $t_1 = t_2 = t$. In general the two conditions fall
on different values: $t_1$ may be smaller than $4$ and $t_2$ larger than $n-4$. For
example the theorem applies to a $(3,4,7)$-selector, that is, to a median network for
$7$ inputs, although neither $3$ nor $4$ leaves four inputs on each side. The proof shows
why: the minimum paths are controlled by the inputs with $t_2$ ones and the maximum
paths by the inputs with $t_1$ ones. To our knowledge this form has not appeared before;
the statements for one value $t$, Theorem~\ref{thm:lemma} and the lemma
of~\cite{martino} for one rank, are the case in which one $t$ satisfies both conditions.

\begin{proof}
By the zero-one principle $N$ maps all zero-one inputs with $t_1$ ones to one vector and
all zero-one inputs with $t_2$ ones to one vector. We write $x_a$ for the input on line
$a$. Suppose that every minimum path and every maximum path has at most two comparators.

Think of each input $x$ as carrying a \emph{minimum token} and a \emph{maximum token},
which show where the value of $x$ would be if it were the smallest, respectively the
largest, of all inputs. A comparator moves all minimum tokens on its two lines to its
output for the smaller value and all maximum tokens to its output for the larger value.
By assumption no token passes through more than two comparators.

Call a line \emph{fresh} as long as no comparator has touched it. Suppose first that no
comparator ever touches a line that is not fresh. Then the comparators are pairwise
disjoint and each line ends with an input $x_a$ (put $b = a$), with $\min(x_a, x_b)$ or with
$\max(x_a, x_b)$ for two inputs. In the first two cases the line ends with a $1$ when
$x_a = x_b = 1$ and with a $0$ when $x_a = 0$. Since $2 \le t_2 \le n-1$ there are
inputs with $t_2$ ones of both kinds, which contradicts the fact that all of them give
the same vector. In the third case the line ends with a $0$ when $x_a = x_b = 0$ and with
a $1$ when $x_a = 1$; since $1 \le t_1 \le n-2$ there are inputs with $t_1$ ones of both
kinds, again a contradiction.

Otherwise let $c$ be the first comparator that touches a line $p$ that is
not fresh. All earlier comparators are pairwise disjoint; exactly one of them touched
$p$, say on the lines $p$ and $p'$. Let $w$ be the value on the other line of $c$ just
before $c$: it is an input, or the smaller or the larger of the two inputs of one
earlier comparator.

\emph{Case 1: $p$ holds $\min(x_p, x_{p'})$.} The minimum tokens of $p$ and $p'$ are on
$p$ and have passed one comparator. After $c$ they are on the output $L$ of $c$ for the
smaller value and have passed two. No later comparator can touch $L$, since these
tokens would pass a third one. So $L$ ends with the value
$v = \min(x_p, x_{p'}, w)$, which depends on a set $D$ of at most four inputs. If all
inputs in $D$ are $1$ then $v = 1$, and if $x_p = 0$ then $v = 0$. Since $t_2 \ge 4$
there is an input with $t_2$ ones that is $1$ on $D$, and since $t_2 \le n-1$ there is
an input with $t_2$ ones and $x_p = 0$. The two give different values on $L$, which
contradicts the fact that all inputs with $t_2$ ones give the same vector.

\emph{Case 2: $p$ holds $\max(x_p, x_{p'})$.} Symmetrically, the output $L$ of $c$ for
the larger value is touched by no later comparator and ends with
$v = \max(x_p, x_{p'}, w)$, which depends on at most four inputs. If all of them are $0$
then $v = 0$, and if $x_p = 1$ then $v = 1$. Since $n - t_1 \ge 4$ there is an input
with $t_1$ ones of the first kind, and since $t_1 \ge 1$ one of the second kind. This
contradicts the fact that all inputs with $t_1$ ones give the same vector.
\end{proof}

Case~1 uses only the inputs with $t_2$ ones and the condition $4 \le t_2 \le n-1$;
Case~2 uses only the inputs with $t_1$ ones and the condition $1 \le t_1 \le n-4$. The
assumption $t_1 \le t_2$ is not used in the proof; it is there because of
Definition~\ref{def:two}.

\begin{corollary}\label{cor:gstep}
If $1 \le t_1 \le t_2 \le n-1$, $t_1 \le n-4$ and $t_2 \ge 4$, then
\[
  \g(n;t_1,t_2) \;\ge\; \min\{\, \g(n-1;t_1,t_2),\; \g(n-1;t_1-1,t_2-1) \,\} + 3 ,
\]
where $\g(m;0,t)$ and $\g(m;t,m)$ stand for $\U_t(m)$.
\end{corollary}

\begin{proof}
Take a network of least size. By Theorem~\ref{thm:general} some minimum path or some
maximum path has $k \ge 3$ comparators; apply Lemma~\ref{lem:deletion}.
\end{proof}

Corollary~\ref{cor:step} is the case $t_1 = t_2$. Outside that case the corollary
reaches small networks that no statement for a single $t$ covers. For example, with the
values $\g(6;2,3) = \g(6;3,4) = 10$ and $\g(7;2,4) = \g(7;3,5) = 13$ of
Section~\ref{sec:tables}, it gives $\g(7;3,4) \ge 10 + 3 = 13$ and
$\g(8;3,5) \ge 13 + 3 = 16$, the sizes of the median networks for $7$ and $8$ inputs. We
compared the corollary with all exact values for up to $9$ inputs: it applies to $54$ triples
$(n,t_1,t_2)$ with $5 \le n \le 9$, of which $50$ lie outside the range
$4 \le t_1 \le t_2 \le n-4$, and it holds with equality in $17$ of the $54$.

\paragraph{Formal proof.}
Theorem~\ref{thm:general} has been formalised and checked in Lean~4 with Mathlib. The
formal statement is in zero-one form: a network, given as a list of comparators of either
orientation, that maps all inputs with $t_1$ ones to one vector and all inputs with $t_2$
ones to one vector, where $1 \le t_1 \le n-4$ and $4 \le t_2 \le n-1$ (no order between
$t_1$ and $t_2$ is assumed), has an input whose minimum path or
maximum path has at least three comparators. The formal proof follows the proof above and
uses no axioms beyond the three standard ones of Lean. Two further checked statements say
that the tokens used to define the paths are where the single smallest, respectively
largest, input is. The zero-one principle, Lemma~\ref{lem:deletion} and the corollaries
are not formalised. The files are in the repository named in ``Data and code''.

\begin{remark}
The hypothesis cannot be dropped altogether: there is a $(3,6)$-selector with $8$
comparators, the least possible, in which all minimum and maximum paths have at most
two comparators. The proof shows where $t_2 \ge 4$ is used: with $t_2 = 3$ no input
with three ones is $1$ on all four inputs of which $v$ is the minimum.
Whether an analogous statement with four comparators holds for $8 \le t \le n-8$ is open;
our searches have not yielded a proof by the same argument.
\end{remark}

\begin{proof}[Proof of Corollary~\ref{cor:linear}]
By induction on $t$, and for fixed $t$ on $n$. For $t = 4$ this is~\cite[Theorem A]{tomar}.
Let $t \ge 5$. For $n = 2t$ Corollary~\ref{cor:step} gives
$\U_t(2t) \ge \min\{\U_t(2t-1), \U_{t-1}(2t-1)\} + 3$, and both terms equal
$\U_{t-1}(2t-1) \ge 3(2t-1) - 11$ by duality and the case $t-1$. For $n > 2t$ we have
$\U_t(n-1) \ge 3(n-1) - 11$ by induction on $n$ and $\U_{t-1}(n-1) \ge 3(n-1)-11$ by the case $t-1$.
\end{proof}

\section{Selection: proof of Theorem~\ref{thm:selection}}\label{sec:selection}

We use the values $\U_4(9) = 17$, $\U_4(10) = 20$, $\U_4(11) = 23$ and $\U_4(12) = 26$
from~\cite{tomar}; we have reproduced them with our own programs (Section~\ref{sec:search}).

\begin{align*}
\U_5(10) &\ge \min\{\U_5(9), \U_4(9)\} + 3 = 17 + 3 = 20 && (\U_5(9) = \U_4(9) \text{ by duality}),\\
\U_5(11) &\ge \min\{\U_5(10), \U_4(10)\} + 3 = 20 + 3 = 23,\\
\U_5(12) &\ge \min\{\U_5(11), \U_4(11)\} + 3 = 23 + 3 = 26,\\
\U_6(12) &\ge \min\{\U_6(11), \U_5(11)\} + 3 = 23 + 3 = 26 && (\U_6(11) = \U_5(11)),\\
\U_5(13) &\ge \min\{\U_5(12), \U_4(12)\} + 3 = 26 + 3 = 29 .
\end{align*}

Networks of these sizes were found by our computer search and are listed and drawn in
Appendix~\ref{app:networks}; Figure~\ref{fig:halvers} shows the two halvers. We know of
no published list of halvers or of their least sizes to compare with; what is new here is
that $20$ and $26$ comparators cannot be improved. Each was
checked on all $\binom{n}{t}$ zero-one inputs with exactly $t$ ones by a program that is
independent of the search.

\begin{figure}[ht]
\centering
\input{fig_halver10}

\bigskip
\input{fig_halver12}
\caption{Optimal halvers: $10$ inputs with $20$ comparators (top) and $12$ inputs with
$26$ comparators (bottom). The larger half ends on the lines marked ``top''.}
\label{fig:halvers}
\end{figure}
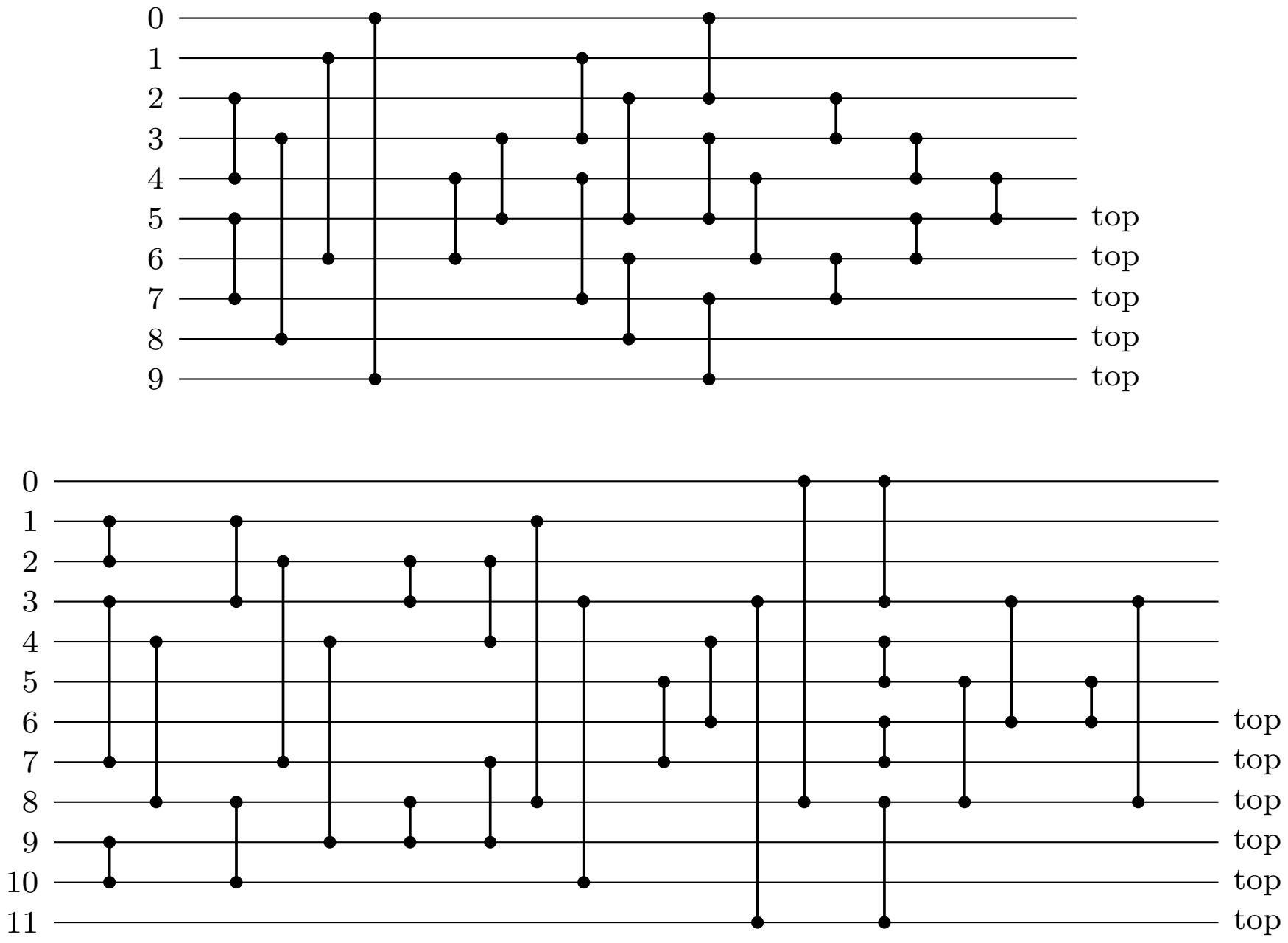

The values $\U_4(13) = 29$ and $\U_4(14) = 32$ are obtained by search. The upper bounds
are networks of size $3n-10$ (Appendix~\ref{app:networks}). For the lower bounds,
Lemma~\ref{lem:deletion} shows that in a $(4,13)$-selector with at most $28$ comparators
every minimum path has at most $28 - \U_4(12) = 2$ comparators, and in a
$(4,14)$-selector with at most $31$ comparators at most $31 - \U_4(13) = 2$. The search
of Section~\ref{sec:search} shows that no such network exists. SiliconRaven~\cite{topk} reports a Lean proof of
$\U_4(n)=3n-10$ for all $n\ge6$, covering both cases. The repository describes
the work as AI-generated and unreviewed. We have not checked that proof and
our bounds do not rely on it.

With $\U_4(13) = 29$ the step applies once more:
$\U_5(14) \ge \min\{\U_5(13), \U_4(13)\} + 3 = 29 + 3 = 32$. A $(5,14)$-selector with $32$
comparators is listed in Appendix~\ref{app:networks}. It was not found by the search that
gave the other networks, whose best result for $14$ inputs has $33$ comparators, but by
insertion as in \Cref{sec:insertion}: starting from selectors on $11$ lines, one line with
three comparators was added three times, keeping all selectors found at each level.
So $\U_5(n) = 3n - 10$ for $10 \le n \le 14$.

In the same way $\U_6(15) \ge \min\{\U_6(14), \U_5(14)\} + 3 \ge 35$.
Table~\ref{tab:sel} collects what is now known for $t = 5, 6, 7$.

\begin{table}[ht]
\centering
\begin{tabular}{c|cccccc}
\toprule
$n$ & 10 & 11 & 12 & 13 & 14 & 15 \\
\midrule
$\U_5(n)$ & \textbf{20} & \textbf{23} & \textbf{26} & \textbf{29} & \textbf{32} & 35--36 \\
$\U_6(n)$ &             &             & \textbf{26} & 29--30      & 32--34 & 35--37 \\
$\U_7(n)$ &             &             &             &             & 32--33 & 35--37 \\
\bottomrule
\end{tabular}
\caption{Least sizes of $(t,n)$-selectors for $n \ge 2t$. Bold: exact. Otherwise: lower
bound from Corollary~\ref{cor:step} and size of the smallest network we found.}
\label{tab:sel}
\end{table}

\section{Median networks: proof of Theorem~\ref{thm:median}}\label{sec:median}

By Proposition~\ref{prop:median} the least sizes in question are $\g(10;4,6)$,
$\g(11;5,6)$, $\g(12;5,7)$ and $\g(13;6,7)$. We use the following values, computed by
exhaustive search as described in Sections~\ref{sec:search} and~\ref{sec:tables}:
\begin{align*}
\g(9;4,5) &= \g(9;3,4) = \g(9;3,5) = 19, \\
\g(10;4,6) &= \g(10;3,5) = \g(10;4,5) = \g(10;3,4) = 22, \\
\g(11;4,6) &\ge 26 .
\end{align*}
The first, $\g(9;4,5) = 19$, is the size of the median network for $9$ inputs, known to be
optimal~\cite{smith,dobbelaere}.

\paragraph{Ten inputs.} With $t_1 = 4$, $t_2 = 6$ and $n = 10$ Corollary~\ref{cor:gstep} gives
\[ \g(10;4,6) \ge \min\{\g(9;4,6), \g(9;3,5)\} + 3 = 19 + 3 = 22, \]
since $\g(9;4,6) = \g(9;3,5)$ by reversal.

\paragraph{Eleven inputs.} Using $\g(9;5,6) = \g(9;3,4)$ and then $\g(10;5,6) = \g(10;4,5)$, both by reversal,
\begin{align*}
\g(10;5,6) &\ge \min\{\g(9;5,6), \g(9;4,5)\} + 3 = 19 + 3 = 22, \\
\g(11;5,6) &\ge \min\{\g(10;5,6), \g(10;4,5)\} + 3 = 22 + 3 = 25 .
\end{align*}

\paragraph{Twelve inputs.}
$\g(12;5,7) \ge \min\{\g(11;5,7), \g(11;4,6)\} + 3 \ge 26 + 3 = 29$, the two terms again
being equal by reversal. Here the bound $\g(11;4,6) \ge 26$ is one more than what
Corollary~\ref{cor:gstep} gives ($22 + 3$) and comes from a search:
by Lemma~\ref{lem:deletion}, in an $(4,6,11)$-selector with at most $25$ comparators every
minimum path has at most $25 - \g(10;4,6) = 3$ and every maximum path at most
$25 - \g(10;3,5) = 3$ comparators, and the search shows that no such network exists.

\paragraph{Thirteen inputs.} The bounds above give $31$ at once; the missing comparator is
the subject of Section~\ref{sec:insertion} (Theorem~\ref{thm:g12} and
Corollary~\ref{cor:median13}), which shows $\g(12;6,7) = 29$ and hence
$\g(13;6,7) \ge 32$. Without it, Corollary~\ref{cor:gstep} gives
$\g(11;4,5) \ge \min\{\g(10;4,5), \g(10;3,4)\} + 3 = 25$, hence
$\g(12;6,7) \ge \min\{\g(11;6,7), \g(11;5,6)\} + 3 = 28$, using $\g(11;6,7) = \g(11;4,5)$,
and $\g(13;6,7) \ge \g(12;6,7) + 3 \ge 31$.

The networks with $22$, $25$, $29$ and $32$ comparators are those of~\cite{dobbelaere}; we
checked them again on all zero-one inputs of the two relevant weights.
This proves Theorem~\ref{thm:median}, with Section~\ref{sec:insertion} for $13$ inputs. For $10$ inputs the value $22$ was also confirmed
by an exhaustive search that uses neither Theorem~\ref{thm:general} nor path arguments.

\section{The searches}\label{sec:search}

\paragraph{State space.} By the zero-one principle a network is a
$(t_1,t_2,n)$-selector exactly if it maps the set $I_0$ of all zero-one vectors of weight
$t_1$ or $t_2$ to a set with one vector of each weight. A sequence of comparators maps
$I_0$ to some set of vectors, its \emph{image}, and what further comparators can achieve
depends on the image only. Two images that differ by a permutation of the lines are
equivalent. The least size is therefore the length of a shortest path from $I_0$ to a
\emph{terminal} image in the graph whose vertices are images up to permutation of lines;
a terminal image has exactly one vector of each weight, that is, two vectors if
$t_1 < t_2$ and one if $t_1 = t_2$.
This is the method used for sorting networks in~\cite{codish} and for selection
in~\cite{tomar}, applied to two weights at once.

\paragraph{Three programs.}
(a) A plain breadth-first search stores every image reached, in a canonical numbering of
the lines. It uses no other idea and serves as reference; its cost is memory
(up to $6.4 \cdot 10^8$ images on $10$ lines).
(b) Generate-and-prune, following~\cite{codish}: on each level an image $J$ is dropped if
a kept image $K$ of the same level satisfies $\pi(K) \subseteq J$ for a permutation $\pi$
of the lines, because any sequence of comparators that completes $J$ also completes $\pi(K)$,
and with its lines renamed through $\pi^{-1}$ it completes $K$, with the same number of
comparators. This keeps far fewer images but compares them pairwise.
(c) Path limits. Suppose we ask whether a network of size at most $b$ exists, and let
$u$ and $u'$ be the least sizes for the two smaller problems of Lemma~\ref{lem:deletion}.
Then in any such network every minimum path has at most $b - u$ and every maximum path
at most $b - u'$ comparators. The search carries the tokens of the proof of
Theorem~\ref{thm:general} with every image and does not apply a comparator that would
take a token over its limit. Moreover, a line that is not yet constant on one of the two
weight classes must meet another comparator; if it holds a token that has reached its
limit, the image is discarded. Finally, an image at depth $d$ is discarded when it cannot
be completed with $b - d$ further comparators by one of two counts: a comparator maps at
most two vectors of an image to the same vector, so a weight class with $c$ vectors needs
at least $\lceil \lg c \rceil$ more comparators; and a comparator touches two lines, so
$m$ lines that are not yet constant on both weight classes need at least
$\lceil m/2 \rceil$.

\begin{proposition}\label{prop:sound}
Suppose the least size $s$ is at most $b$. Then program (c), with the limits $b-u$ and
$b-u'$ and with images merged or pruned as in (a) or (b) regardless of their tokens,
reaches a terminal image at depth $s$.
\end{proposition}

\begin{proof}
Every network of size $s \le b$ respects the limits by Lemma~\ref{lem:deletion}: a
minimum path with $k$ comparators leaves a network of size $s - k \ge u$ for the smaller
problem, so $k \le b - u$, and likewise for maximum paths. Let $N$ be a network of least
size $s$. None of its comparators leaves the current image unchanged or merely permutes
its lines, since such a comparator could be removed and the lines after it renamed. We
show by induction on $d \le s$ that some image kept at depth $d$ was produced by a
sequence $P$ that is the beginning of a network of size $s$. The next comparator of that
network is allowed by the tokens of $P$. The resulting image is not discarded: a token
at its limit sits on a line that meets no later comparator of the network, so this line
is already constant on both weight classes; and the image is completed by the remaining
comparators, whose number is at most $b$ minus the depth, so neither count can exceed it.
If the image is dropped because $\pi(K) \subseteq J$ for a kept image $K$ produced by
$P'$, then $P'$ followed by the rest of the network with its lines renamed through
$\pi^{-1}$ is again a network of size $s$, so the claim passes to $P'$. The same holds
when the image is merged with an equal image produced earlier by another sequence.
\end{proof}

The point of Proposition~\ref{prop:sound} is that merging on the image alone is correct
only because the limits follow from the size. When the limits are $(2,2)$ and
$4 \le t_1 \le t_2 \le n-4$ the search dies after about $n/2$ levels with one image per
level; this observation is what led to Theorem~\ref{thm:general}.

\paragraph{Certificates.}
A negative answer of program (b) or (c) is a long computation. To make it checkable, the
search writes for every level the list of kept images, each given by its parent and one
comparator, and for every image it generated the kept image $K$ that covers it together
with the permutation $\pi$. A separate program, which shares no code with the searches
and performs no search, replays this: it rebuilds the kept images, recomputes the tokens,
and for every kept image and every pair of lines decides whether the comparator merges
nothing, breaks a limit, cannot be completed in time by the two counts above, leads to
an image discarded for a token at its limit,
completes a network, or must be covered, in which case it applies $\pi$ and tests the
inclusion. This is the approach of~\cite{codish} to trusting large searches, and of the
closure checks in~\cite{tomar}. The checker rejects certificates in which one witness is altered or one
entry is removed, and certificates for false statements.
Certificates were produced and accepted for the searches with path limits on $9$ and $10$
lines and for the statement $\g(11;4,6) > 25$, on which the case of $12$ inputs of
Theorem~\ref{thm:median} rests: that certificate has $9.4 \cdot 10^6$ kept images on $24$
levels, and the checker examined $5.2 \cdot 10^8$ pairs of an image and a comparator, of
which $1.4 \cdot 10^8$ needed a witness.

The searches for $\U_4(13) > 28$ and $\U_4(14) > 31$ were also repeated with a
certificate, and the checker accepted both ($3.7 \cdot 10^7$ and $3.1 \cdot 10^8$ pairs
examined on $27$ and $30$ levels). All three certificates were also accepted by two further checkers, each written by a
different language model from a description in prose of the file format and of the
rules, without access to our programs.

\paragraph{Runs.}
Table~\ref{tab:runs} lists the computations on which Theorems~\ref{thm:median}
and~\ref{thm:selection} depend. The certificate-producing searches ran on a 16-core desktop.
The plain searches on $10$ lines and additional searches for $\U_4(13)$
ran on a larger server.

\begin{table}[ht]
\centering
\small\setlength{\tabcolsep}{3.5pt}
\begin{tabular}{llll}
\toprule
statement & program & limits & images kept \\
\midrule
$\g(9;4,5)=\g(9;3,4)=\g(9;3,5)=19$ & (a) and (b) & none & $\le 2.3\cdot 10^6$ (a) \\
$\g(10;4,6)=22$ & (a) & none & $6.4\cdot 10^8$ \\
$\g(10;3,5)=22$ & (a) & none & $2.0\cdot 10^8$ \\
$\g(11;4,6) > 25$ & (c) with (b), mirrored; certificate & $(3,3)$ & $9.4\cdot 10^6$ \\
$\U_4(13) > 28$ & (c) with (b); (c) with (a); certificate & $(2,-)$ & $4.8\cdot 10^5$; $3.3\cdot 10^8$ \\
$\U_4(14) > 31$ & (c) with (b), mirrored; certificate & $(2,-)$ & $3.4\cdot 10^6$ \\
\bottomrule
\end{tabular}
\caption{Searches behind the theorems. ``Limits'' are the bounds on minimum and maximum
paths that follow from the size by Lemma~\ref{lem:deletion}. ``Mirrored'': the run was
repeated on the reversed problem, $\g(11;5,7)$ and $\U_{10}(14)$ respectively.}
\label{tab:runs}
\end{table}

\section{Exact sizes of two-sided selectors on up to 10 lines}\label{sec:tables}

For every $n \le 10$ and all $1\le t_1 < t_2\le n-1$ we determined $\g(n;t_1,t_2)$. For $n \le 9$ this
was done by programs (a) and (b) independently, and program (b) also outputs a network of
that size, which was verified. For $n = 10$ all values were obtained by the plain search
(a); those for $(3,4)$, $(3,5)$, $(3,6)$, $(3,7)$, $(4,5)$ and $(4,6)$ were confirmed by
searches with path limits (for $(4,5)$ on the reversed problem $(5,6)$). Table~\ref{tab:g} gives the values for $n = 9$ and $n = 10$; the remaining entries
follow from $\g(n;t_1,t_2) = \g(n;n-t_2,n-t_1)$. The entries with $t_2 = t_1 + 1$ are the
least sizes of networks that put the $(t_1+1)$-th largest value on a fixed line, written
$\hat V_{t_1+1}(n)$ in~\cite{knuth3}.

\begin{table}[ht]
\centering
\input{tab_g9}

\bigskip
\input{tab_g10}
\caption{$\g(n;t_1,t_2)$ for $n = 9$ (top) and $n = 10$ (bottom), for $t_1 + t_2 \le n$.}
\label{tab:g}
\end{table}

\begin{figure}[ht]
\centering
\input{fig_g10_3_6}
\caption{A network with $23$ comparators that moves the three largest of ten inputs to
the lines $7, 8, 9$ and the four smallest to the lines $0, \dots, 3$. No network with
$22$ comparators does this.}
\label{fig:g1036}
\end{figure}
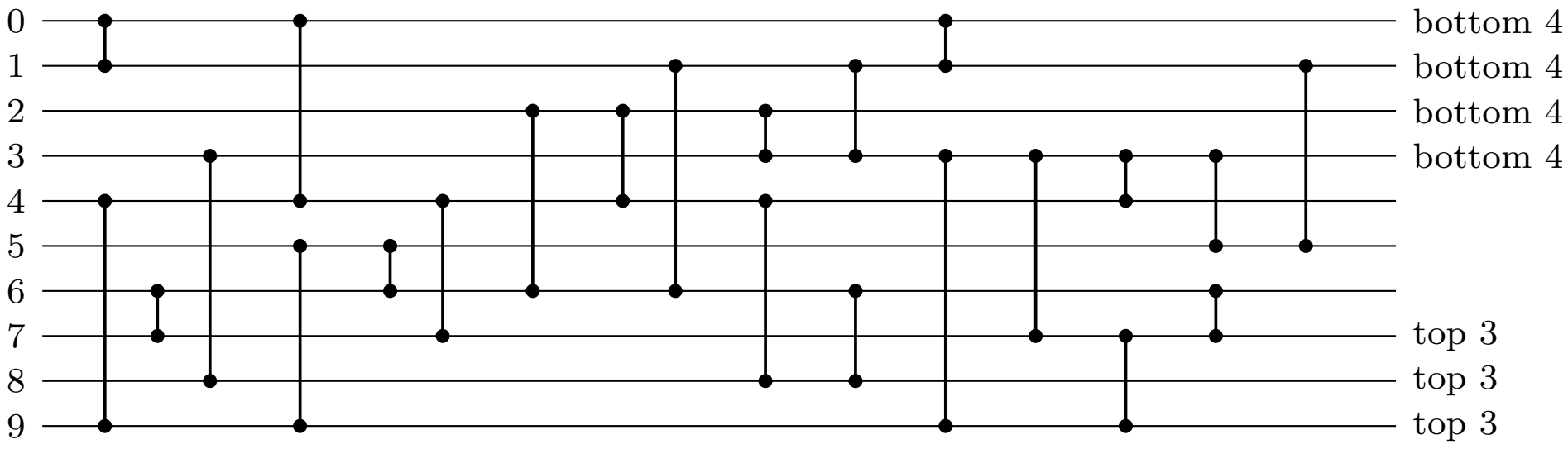

On $10$ lines the values with $3 \le t_1$ all equal $22$, with one exception: dividing
ten inputs into the three largest, the three in the middle and the four smallest (or,
by reversal, four, three and three) needs $23$ comparators (Figure~\ref{fig:g1036}).

\input{sec_insertion}

\section{Summary and open cases}\label{sec:open}

This paper presented the three-comparator lemma, a statement about the path followed by
the smallest and by the largest value through a selection network, which has a short
proof and requires no computer. The main results are the following.
\begin{enumerate}
\item \emph{The lemma} (Theorem~\ref{thm:lemma}): in a network
that selects the $t$ largest of $n$ inputs with $4 \le t \le n-4$, some input meets at
least three comparators as the smallest or as the largest value. It raises the known
step between the least sizes for $n-1$ and $n$ inputs from two to three comparators
(Corollary~\ref{cor:step}). (For networks
that deliver one value of fixed rank the step was found independently, three weeks
earlier, by Martino~\cite{martino}, who has the priority for that case.)
\item \emph{The stronger, two-sided form of the lemma} (Theorem~\ref{thm:general} and
Corollary~\ref{cor:gstep}), which is a new result of this paper and, to our knowledge,
appears nowhere else. It concerns a network that selects the $t_1$ largest and also the
$t_2$ largest, $t_1 \le t_2$, and it is stronger because it asks less: the same
conclusion holds as soon as $t_1 \le n-4$ and $t_2 \ge 4$. The two conditions may thus be
met by different values, and neither value needs four inputs on each side, as the form
for a single $t$ requires. For example, the median network for $7$ inputs selects the
$3$ largest and the $4$ largest; neither $3$ nor $4$ lies between $4$ and $n - 4 = 3$, so
the form for a single $t$ says nothing, while the two-sided form applies and gives the
step of three comparators. The proof has been checked in Lean~4.
\item \emph{Median networks} (Theorem~\ref{thm:median}): the smallest known median
networks for $10$, $11$, $12$ and $13$ inputs, with $22$, $25$, $29$ and $32$
comparators, are optimal. For $11$ inputs, and
through his certified bounds for $10$ inputs, the priority is Martino's~\cite{martino};
the cases of $12$ and $13$ inputs are new. For $10$, $11$ and $12$ inputs the bound
follows from the lemma and small searches; for $13$ inputs it needs the method of the
next item.
\item \emph{Complete lists of networks of least size} (\Cref{sec:insertion}): a method
that reconstructs all optimal networks up to equivalence when each has an
extreme path of length three whose deletion leaves an optimal network of the
corresponding smaller type. Starting from direct enumeration on eight lines,
it gives $6\,022$ classes of optimal median networks
on $11$ inputs. The final insertion step shows that no network
of the type $(5,6)$ on $12$ lines has $28$ comparators, hence $\g(12;5,6) = 29$, which
gives the median of $13$ inputs. Two programs agreed at every step.
\item \emph{Selection networks} (Theorem~\ref{thm:selection}): $\U_5(10) = 20$,
$\U_5(11) = 23$, $\U_5(12) = \U_6(12) = 26$, $\U_5(13) = 29$ and $\U_5(14) = 32$, with
networks of these sizes found by our searches. In particular a halver needs exactly $20$ comparators for
$10$ inputs and $26$ for $12$ inputs. Also $\U_4(13) = 29$ and $\U_4(14) = 32$, which
agrees with the broader claim in~\cite{topk}.
\item \emph{A general lower bound} (Corollary~\ref{cor:linear}): $\U_t(n) \ge 3n - 11$
for all $t \ge 4$ and $n \ge 2t$, which improves on the earlier bounds for halvers on
$10$ to $36$ inputs.
\item \emph{Two-sided selection} (\Cref{sec:tables}): the exact least sizes of all
networks that select on two sides for up to $10$ inputs.
\item \emph{Checkable searches} (\Cref{sec:search}): the searches for
$\g(11;4,6) > 25$, $\U_4(13) > 28$ and $\U_4(14) > 31$ produced certificates accepted by
independent checkers, every step of the insertion method was repeated with a second
program, and the networks were validated using the zero-one principle.
\end{enumerate}

Several values are now known up to one comparator:
$\U_6(13)$ ($29$ or $30$), $\U_7(14)$ ($32$ or $33$) and $\U_5(15)$ ($35$ or $36$). If $\U_6(13) = 30$, then
$\U_7(14) = 33$ by Corollary~\ref{cor:step}. For $t = 5$ our networks have $3n-10$
comparators up to $n = 14$ and $3n-9$ from $n = 15$ to $n = 19$, while the lower bound
from Corollary~\ref{cor:step} is $3n - 10$ as long as $\U_4(n-1) = 3(n-1)-10$; so
$\U_5(n)$ is known up to one comparator in that range, and the question is whether, as
for $\U_3(n)$~\cite{yao,tomar}, the size leaves the line $3n - 10$ at some point.
Each of these cases asks for a search with path limits $(3,3)$ on $13$ to $15$ lines,
which is beyond the search programs described here. The insertion method of
\Cref{sec:insertion} may reach some of them, since it needs the complete lists one level
below and not a search on the full number of lines; the lists grow quickly, however
($1.4\cdot 10^8$ networks for the type $(4,5)$ on $11$ lines).

\section*{Statement on the use of AI}
\paragraph{Use of AI tools in the research.}
The author conceived and directed the investigation, established
its objectives, determined which results to pursue and report,
and reviewed the mathematical arguments and their presentation.
Throughout the investigation, generative AI tools were used
under the author's direction and supervision to assist with
mathematical reasoning, proof development, programming and
computational experimentation.

The author used Claude (Anthropic), primarily Claude Fable~5.2
and, to a lesser extent, Claude Opus~5.5, to assist with developing proofs,
write the programs and run the searches. The exhaustive
searches themselves were carried out by conventional CPU
programs without any language-model inference.

Two additional models, Kimi~K3.1~Pro (Moonshot AI) and
GLM~5.3~Flash (Z.ai), were used for supplementary checks
and independent implementations.

First, the models were asked to examine the proofs of
Theorem~\ref{thm:general} and its selection case for possible
errors or omissions, in eight runs in total, and the argument
of \Cref{sec:insertion}, in six runs in total. No errors
were reported in these runs. These examinations served only
as supplementary checks. A later review with
ChatGPT (OpenAI) found an error in the definition of equivalence in
\Cref{sec:insertion}, which has been corrected.

Second, the models were used to produce the independent
certificate checkers of \Cref{sec:search}, from prose specifications
of the certificate format and verification rules, without
access to our original programs. Only checkers that agreed
with our original checker on a collection of valid, false
and damaged test certificates were subsequently used to
verify the large certificates.

Third, the models were used to produce the alternative
implementations described in \Cref{sec:insertion}, covering
insertion, enumeration on $8$ lines and the token-based
search for Lemma~\ref{lem:side}. These implementations were
developed from prose specifications without access to our
original programs. For the token-based search, the
specification included the rules for discarding states.

The $(5,14)$-selector with $32$ comparators reported in
Appendix~\ref{app:networks} was obtained in a separate
investigation conducted with the assistance of
GPT-6.3~Astra (OpenAI) and was verified using the programs
of the present paper. The fast exact normal form of
\Cref{sec:insertion} and the corresponding class counts
originated in the same investigation. The program that
checks these counts by means of class invariants was
developed with the assistance of Claude.

Model reviews provide no proof of correctness. The alternative programs
test implementation choices but can share errors in the specifications. Theorem~\ref{thm:general}
was formally checked in Lean~4, and every network was validated
by a separate program. The lower bound for 13-input medians relies on replicated
exhaustive enumeration without a replayable certificate. The checks made for the individual
searches are described in Table~\ref{tab:runs} and in
Sections~\ref{sec:tables} and~\ref{sec:insertion}.
The author reviewed the mathematical arguments and takes
full responsibility for the results and their interpretation.

\paragraph{Use of AI tools in the preparation of the manuscript.}
During the preparation of this manuscript, the author used Claude
(Anthropic) to assist in writing and revising the text and to improve
its clarity and readability. The author used ChatGPT (OpenAI) to review the
proofs, to compare the computational claims with the records of the runs, and to revise
the text, including the description of AI use in the research and this declaration.
OpenAI Codex also assisted with revision, reference checks, computational
replays and the correction of the second path checker.
The author determined the scientific content and structure of the
manuscript.

After using these tools, the author reviewed and edited the text
as needed and takes full responsibility for the content of the
paper.

\section*{Data and code}
The \texttt{selection-paper} directory of SNpy revision
\texttt{829effe}~\cite{artifact} contains the Lean proof of
Theorem~\ref{thm:general}, search programs, three certificate checkers,
network witnesses, the table for up to nine lines, logs and class counts
with checksums. The file \texttt{REPRODUCE.md} gives the commands to
regenerate the three large certificates and the five retained insertion
lists, which are omitted from the Git repository. It also documents the
correction of the second path checker and the $16$ regression cases.
The 13-input median result depends on replicated exhaustive enumeration
and has no replayable certificate. Individual networks can be drawn, checked
and converted to hardware descriptions at
\url{https://mvsoliveira.github.io/SNpy/}.

\appendix
\section{Networks}\label{app:networks}

Selectors referred to in Section~\ref{sec:selection}, as lists of comparators and, for those not shown in Figure~\ref{fig:halvers}, as diagrams (Figures~\ref{fig:app6_11}--\ref{fig:app5_14}). A comparator $i{:}j$ puts the
smaller value on line $i$; the $t$ largest values end on the lines $n-t, \dots, n-1$.

\input{app_networks}

\input{app_figs}

\clearpage
\bibliographystyle{unsrt}
\bibliography{refs}
\end{document}

%% file: fig_sort4.tex
\begin{tikzpicture}[wire/.style={line width=0.4pt},cmp/.style={line width=0.7pt}]
\draw[wire] (0,0.00) -- (3.08,0.00);
\draw[wire] (0,-0.36) -- (3.08,-0.36);
\draw[wire] (0,-0.72) -- (3.08,-0.72);
\draw[wire] (0,-1.08) -- (3.08,-1.08);
\draw[cmp] (0.50,0.00) -- (0.50,-0.36);\fill (0.50,0.00) circle (1.6pt) (0.50,-0.36) circle (1.6pt);
\draw[cmp] (0.50,-0.72) -- (0.50,-1.08);\fill (0.50,-0.72) circle (1.6pt) (0.50,-1.08) circle (1.6pt);
\draw[cmp] (1.22,0.00) -- (1.22,-0.72);\fill (1.22,0.00) circle (1.6pt) (1.22,-0.72) circle (1.6pt);
\draw[cmp] (1.64,-0.36) -- (1.64,-1.08);\fill (1.64,-0.36) circle (1.6pt) (1.64,-1.08) circle (1.6pt);
\draw[cmp] (2.36,-0.36) -- (2.36,-0.72);\fill (2.36,-0.36) circle (1.6pt) (2.36,-0.72) circle (1.6pt);
\node[left,font=\scriptsize] at (0,0.00) {0};
\node[left,font=\scriptsize] at (0,-0.36) {1};
\node[left,font=\scriptsize] at (0,-0.72) {2};
\node[left,font=\scriptsize] at (0,-1.08) {3};
\end{tikzpicture}

%% file: fig_halver10.tex
\begin{tikzpicture}[wire/.style={line width=0.4pt},cmp/.style={line width=0.7pt}]
\draw[wire] (0,0.00) -- (8.06,0.00);
\draw[wire] (0,-0.36) -- (8.06,-0.36);
\draw[wire] (0,-0.72) -- (8.06,-0.72);
\draw[wire] (0,-1.08) -- (8.06,-1.08);
\draw[wire] (0,-1.44) -- (8.06,-1.44);
\draw[wire] (0,-1.80) -- (8.06,-1.80);
\draw[wire] (0,-2.16) -- (8.06,-2.16);
\draw[wire] (0,-2.52) -- (8.06,-2.52);
\draw[wire] (0,-2.88) -- (8.06,-2.88);
\draw[wire] (0,-3.24) -- (8.06,-3.24);
\draw[cmp] (0.50,-1.80) -- (0.50,-2.52);\fill (0.50,-1.80) circle (1.6pt) (0.50,-2.52) circle (1.6pt);
\draw[cmp] (0.50,-0.72) -- (0.50,-1.44);\fill (0.50,-0.72) circle (1.6pt) (0.50,-1.44) circle (1.6pt);
\draw[cmp] (0.92,-1.08) -- (0.92,-2.88);\fill (0.92,-1.08) circle (1.6pt) (0.92,-2.88) circle (1.6pt);
\draw[cmp] (1.34,-0.36) -- (1.34,-2.16);\fill (1.34,-0.36) circle (1.6pt) (1.34,-2.16) circle (1.6pt);
\draw[cmp] (1.76,0.00) -- (1.76,-3.24);\fill (1.76,0.00) circle (1.6pt) (1.76,-3.24) circle (1.6pt);
\draw[cmp] (2.48,-1.44) -- (2.48,-2.16);\fill (2.48,-1.44) circle (1.6pt) (2.48,-2.16) circle (1.6pt);
\draw[cmp] (2.90,-1.08) -- (2.90,-1.80);\fill (2.90,-1.08) circle (1.6pt) (2.90,-1.80) circle (1.6pt);
\draw[cmp] (3.62,-1.44) -- (3.62,-2.52);\fill (3.62,-1.44) circle (1.6pt) (3.62,-2.52) circle (1.6pt);
\draw[cmp] (3.62,-0.36) -- (3.62,-1.08);\fill (3.62,-0.36) circle (1.6pt) (3.62,-1.08) circle (1.6pt);
\draw[cmp] (4.04,-0.72) -- (4.04,-1.80);\fill (4.04,-0.72) circle (1.6pt) (4.04,-1.80) circle (1.6pt);
\draw[cmp] (4.04,-2.16) -- (4.04,-2.88);\fill (4.04,-2.16) circle (1.6pt) (4.04,-2.88) circle (1.6pt);
\draw[cmp] (4.76,0.00) -- (4.76,-0.72);\fill (4.76,0.00) circle (1.6pt) (4.76,-0.72) circle (1.6pt);
\draw[cmp] (4.76,-2.52) -- (4.76,-3.24);\fill (4.76,-2.52) circle (1.6pt) (4.76,-3.24) circle (1.6pt);
\draw[cmp] (4.76,-1.08) -- (4.76,-1.80);\fill (4.76,-1.08) circle (1.6pt) (4.76,-1.80) circle (1.6pt);
\draw[cmp] (5.18,-1.44) -- (5.18,-2.16);\fill (5.18,-1.44) circle (1.6pt) (5.18,-2.16) circle (1.6pt);
\draw[cmp] (5.90,-0.72) -- (5.90,-1.08);\fill (5.90,-0.72) circle (1.6pt) (5.90,-1.08) circle (1.6pt);
\draw[cmp] (5.90,-2.16) -- (5.90,-2.52);\fill (5.90,-2.16) circle (1.6pt) (5.90,-2.52) circle (1.6pt);
\draw[cmp] (6.62,-1.80) -- (6.62,-2.16);\fill (6.62,-1.80) circle (1.6pt) (6.62,-2.16) circle (1.6pt);
\draw[cmp] (6.62,-1.08) -- (6.62,-1.44);\fill (6.62,-1.08) circle (1.6pt) (6.62,-1.44) circle (1.6pt);
\draw[cmp] (7.34,-1.44) -- (7.34,-1.80);\fill (7.34,-1.44) circle (1.6pt) (7.34,-1.80) circle (1.6pt);
\node[left,font=\scriptsize] at (0,0.00) {0};
\node[left,font=\scriptsize] at (0,-0.36) {1};
\node[left,font=\scriptsize] at (0,-0.72) {2};
\node[left,font=\scriptsize] at (0,-1.08) {3};
\node[left,font=\scriptsize] at (0,-1.44) {4};
\node[left,font=\scriptsize] at (0,-1.80) {5};
\node[left,font=\scriptsize] at (0,-2.16) {6};
\node[left,font=\scriptsize] at (0,-2.52) {7};
\node[left,font=\scriptsize] at (0,-2.88) {8};
\node[left,font=\scriptsize] at (0,-3.24) {9};
\node[right,font=\scriptsize] at (8.06,-1.80) {top};
\node[right,font=\scriptsize] at (8.06,-2.16) {top};
\node[right,font=\scriptsize] at (8.06,-2.52) {top};
\node[right,font=\scriptsize] at (8.06,-2.88) {top};
\node[right,font=\scriptsize] at (8.06,-3.24) {top};
\end{tikzpicture}

%% file: fig_halver12.tex
\begin{tikzpicture}[wire/.style={line width=0.4pt},cmp/.style={line width=0.7pt}]
\draw[wire] (0,0.00) -- (10.46,0.00);
\draw[wire] (0,-0.36) -- (10.46,-0.36);
\draw[wire] (0,-0.72) -- (10.46,-0.72);
\draw[wire] (0,-1.08) -- (10.46,-1.08);
\draw[wire] (0,-1.44) -- (10.46,-1.44);
\draw[wire] (0,-1.80) -- (10.46,-1.80);
\draw[wire] (0,-2.16) -- (10.46,-2.16);
\draw[wire] (0,-2.52) -- (10.46,-2.52);
\draw[wire] (0,-2.88) -- (10.46,-2.88);
\draw[wire] (0,-3.24) -- (10.46,-3.24);
\draw[wire] (0,-3.60) -- (10.46,-3.60);
\draw[wire] (0,-3.96) -- (10.46,-3.96);
\draw[cmp] (0.50,-1.08) -- (0.50,-2.52);\fill (0.50,-1.08) circle (1.6pt) (0.50,-2.52) circle (1.6pt);
\draw[cmp] (0.50,-3.24) -- (0.50,-3.60);\fill (0.50,-3.24) circle (1.6pt) (0.50,-3.60) circle (1.6pt);
\draw[cmp] (0.50,-0.36) -- (0.50,-0.72);\fill (0.50,-0.36) circle (1.6pt) (0.50,-0.72) circle (1.6pt);
\draw[cmp] (0.92,-1.44) -- (0.92,-2.88);\fill (0.92,-1.44) circle (1.6pt) (0.92,-2.88) circle (1.6pt);
\draw[cmp] (1.64,-0.36) -- (1.64,-1.08);\fill (1.64,-0.36) circle (1.6pt) (1.64,-1.08) circle (1.6pt);
\draw[cmp] (1.64,-2.88) -- (1.64,-3.60);\fill (1.64,-2.88) circle (1.6pt) (1.64,-3.60) circle (1.6pt);
\draw[cmp] (2.06,-0.72) -- (2.06,-2.52);\fill (2.06,-0.72) circle (1.6pt) (2.06,-2.52) circle (1.6pt);
\draw[cmp] (2.48,-1.44) -- (2.48,-3.24);\fill (2.48,-1.44) circle (1.6pt) (2.48,-3.24) circle (1.6pt);
\draw[cmp] (3.20,-0.72) -- (3.20,-1.08);\fill (3.20,-0.72) circle (1.6pt) (3.20,-1.08) circle (1.6pt);
\draw[cmp] (3.20,-2.88) -- (3.20,-3.24);\fill (3.20,-2.88) circle (1.6pt) (3.20,-3.24) circle (1.6pt);
\draw[cmp] (3.92,-0.72) -- (3.92,-1.44);\fill (3.92,-0.72) circle (1.6pt) (3.92,-1.44) circle (1.6pt);
\draw[cmp] (3.92,-2.52) -- (3.92,-3.24);\fill (3.92,-2.52) circle (1.6pt) (3.92,-3.24) circle (1.6pt);
\draw[cmp] (4.34,-0.36) -- (4.34,-2.88);\fill (4.34,-0.36) circle (1.6pt) (4.34,-2.88) circle (1.6pt);
\draw[cmp] (4.76,-1.08) -- (4.76,-3.60);\fill (4.76,-1.08) circle (1.6pt) (4.76,-3.60) circle (1.6pt);
\draw[cmp] (5.48,-1.80) -- (5.48,-2.52);\fill (5.48,-1.80) circle (1.6pt) (5.48,-2.52) circle (1.6pt);
\draw[cmp] (5.90,-1.44) -- (5.90,-2.16);\fill (5.90,-1.44) circle (1.6pt) (5.90,-2.16) circle (1.6pt);
\draw[cmp] (6.32,-1.08) -- (6.32,-3.96);\fill (6.32,-1.08) circle (1.6pt) (6.32,-3.96) circle (1.6pt);
\draw[cmp] (6.74,0.00) -- (6.74,-2.88);\fill (6.74,0.00) circle (1.6pt) (6.74,-2.88) circle (1.6pt);
\draw[cmp] (7.46,0.00) -- (7.46,-1.08);\fill (7.46,0.00) circle (1.6pt) (7.46,-1.08) circle (1.6pt);
\draw[cmp] (7.46,-2.88) -- (7.46,-3.96);\fill (7.46,-2.88) circle (1.6pt) (7.46,-3.96) circle (1.6pt);
\draw[cmp] (7.46,-1.44) -- (7.46,-1.80);\fill (7.46,-1.44) circle (1.6pt) (7.46,-1.80) circle (1.6pt);
\draw[cmp] (7.46,-2.16) -- (7.46,-2.52);\fill (7.46,-2.16) circle (1.6pt) (7.46,-2.52) circle (1.6pt);
\draw[cmp] (8.18,-1.80) -- (8.18,-2.88);\fill (8.18,-1.80) circle (1.6pt) (8.18,-2.88) circle (1.6pt);
\draw[cmp] (8.60,-1.08) -- (8.60,-2.16);\fill (8.60,-1.08) circle (1.6pt) (8.60,-2.16) circle (1.6pt);
\draw[cmp] (9.32,-1.80) -- (9.32,-2.16);\fill (9.32,-1.80) circle (1.6pt) (9.32,-2.16) circle (1.6pt);
\draw[cmp] (9.74,-1.08) -- (9.74,-2.88);\fill (9.74,-1.08) circle (1.6pt) (9.74,-2.88) circle (1.6pt);
\node[left,font=\scriptsize] at (0,0.00) {0};
\node[left,font=\scriptsize] at (0,-0.36) {1};
\node[left,font=\scriptsize] at (0,-0.72) {2};
\node[left,font=\scriptsize] at (0,-1.08) {3};
\node[left,font=\scriptsize] at (0,-1.44) {4};
\node[left,font=\scriptsize] at (0,-1.80) {5};
\node[left,font=\scriptsize] at (0,-2.16) {6};
\node[left,font=\scriptsize] at (0,-2.52) {7};
\node[left,font=\scriptsize] at (0,-2.88) {8};
\node[left,font=\scriptsize] at (0,-3.24) {9};
\node[left,font=\scriptsize] at (0,-3.60) {10};
\node[left,font=\scriptsize] at (0,-3.96) {11};
\node[right,font=\scriptsize] at (10.46,-2.16) {top};
\node[right,font=\scriptsize] at (10.46,-2.52) {top};
\node[right,font=\scriptsize] at (10.46,-2.88) {top};
\node[right,font=\scriptsize] at (10.46,-3.24) {top};
\node[right,font=\scriptsize] at (10.46,-3.60) {top};
\node[right,font=\scriptsize] at (10.46,-3.96) {top};
\end{tikzpicture}

%% file: tab_g9.tex
\begin{tabular}{c|ccccccc}
\toprule
$t_1 \backslash t_2$ & 2 & 3 & 4 & 5 & 6 & 7 & 8 \\
\midrule
1 & 15 & 16 & 18 & 18 & 17 & 16 & 12 \\
2 &  & 16 & 19 & 19 & 19 & 18 &  \\
3 &  &  & 19 & 19 & 19 &  &  \\
4 &  &  &  & 19 &  &  &  \\
\bottomrule
\end{tabular}

%% file: tab_g10.tex
\begin{tabular}{c|cccccccc}
\toprule
$t_1 \backslash t_2$ & 2 & 3 & 4 & 5 & 6 & 7 & 8 & 9 \\
\midrule
1 & 17 & 18 & 21 & 21 & 21 & 19 & 18 & 13 \\
2 &  & 19 & 22 & 22 & 22 & 21 & 20 &  \\
3 &  &  & 22 & 22 & 23 & 22 &  &  \\
4 &  &  &  & 22 & 22 &  &  &  \\
\bottomrule
\end{tabular}

%% file: fig_g10_3_6.tex
\begin{tikzpicture}[wire/.style={line width=0.4pt},cmp/.style={line width=0.7pt}]
\draw[wire] (0,0.00) -- (10.82,0.00);
\draw[wire] (0,-0.36) -- (10.82,-0.36);
\draw[wire] (0,-0.72) -- (10.82,-0.72);
\draw[wire] (0,-1.08) -- (10.82,-1.08);
\draw[wire] (0,-1.44) -- (10.82,-1.44);
\draw[wire] (0,-1.80) -- (10.82,-1.80);
\draw[wire] (0,-2.16) -- (10.82,-2.16);
\draw[wire] (0,-2.52) -- (10.82,-2.52);
\draw[wire] (0,-2.88) -- (10.82,-2.88);
\draw[wire] (0,-3.24) -- (10.82,-3.24);
\draw[cmp] (0.50,-1.44) -- (0.50,-3.24);\fill (0.50,-1.44) circle (1.6pt) (0.50,-3.24) circle (1.6pt);
\draw[cmp] (0.50,0.00) -- (0.50,-0.36);\fill (0.50,0.00) circle (1.6pt) (0.50,-0.36) circle (1.6pt);
\draw[cmp] (0.92,-2.16) -- (0.92,-2.52);\fill (0.92,-2.16) circle (1.6pt) (0.92,-2.52) circle (1.6pt);
\draw[cmp] (1.34,-1.08) -- (1.34,-2.88);\fill (1.34,-1.08) circle (1.6pt) (1.34,-2.88) circle (1.6pt);
\draw[cmp] (2.06,-1.80) -- (2.06,-3.24);\fill (2.06,-1.80) circle (1.6pt) (2.06,-3.24) circle (1.6pt);
\draw[cmp] (2.06,0.00) -- (2.06,-1.44);\fill (2.06,0.00) circle (1.6pt) (2.06,-1.44) circle (1.6pt);
\draw[cmp] (2.78,-1.80) -- (2.78,-2.16);\fill (2.78,-1.80) circle (1.6pt) (2.78,-2.16) circle (1.6pt);
\draw[cmp] (3.20,-1.44) -- (3.20,-2.52);\fill (3.20,-1.44) circle (1.6pt) (3.20,-2.52) circle (1.6pt);
\draw[cmp] (3.92,-0.72) -- (3.92,-2.16);\fill (3.92,-0.72) circle (1.6pt) (3.92,-2.16) circle (1.6pt);
\draw[cmp] (4.64,-0.72) -- (4.64,-1.44);\fill (4.64,-0.72) circle (1.6pt) (4.64,-1.44) circle (1.6pt);
\draw[cmp] (5.06,-0.36) -- (5.06,-2.16);\fill (5.06,-0.36) circle (1.6pt) (5.06,-2.16) circle (1.6pt);
\draw[cmp] (5.78,-0.72) -- (5.78,-1.08);\fill (5.78,-0.72) circle (1.6pt) (5.78,-1.08) circle (1.6pt);
\draw[cmp] (5.78,-1.44) -- (5.78,-2.88);\fill (5.78,-1.44) circle (1.6pt) (5.78,-2.88) circle (1.6pt);
\draw[cmp] (6.50,-0.36) -- (6.50,-1.08);\fill (6.50,-0.36) circle (1.6pt) (6.50,-1.08) circle (1.6pt);
\draw[cmp] (6.50,-2.16) -- (6.50,-2.88);\fill (6.50,-2.16) circle (1.6pt) (6.50,-2.88) circle (1.6pt);
\draw[cmp] (7.22,-1.08) -- (7.22,-3.24);\fill (7.22,-1.08) circle (1.6pt) (7.22,-3.24) circle (1.6pt);
\draw[cmp] (7.22,0.00) -- (7.22,-0.36);\fill (7.22,0.00) circle (1.6pt) (7.22,-0.36) circle (1.6pt);
\draw[cmp] (7.94,-1.08) -- (7.94,-2.52);\fill (7.94,-1.08) circle (1.6pt) (7.94,-2.52) circle (1.6pt);
\draw[cmp] (8.66,-1.08) -- (8.66,-1.44);\fill (8.66,-1.08) circle (1.6pt) (8.66,-1.44) circle (1.6pt);
\draw[cmp] (8.66,-2.52) -- (8.66,-3.24);\fill (8.66,-2.52) circle (1.6pt) (8.66,-3.24) circle (1.6pt);
\draw[cmp] (9.38,-1.08) -- (9.38,-1.80);\fill (9.38,-1.08) circle (1.6pt) (9.38,-1.80) circle (1.6pt);
\draw[cmp] (9.38,-2.16) -- (9.38,-2.52);\fill (9.38,-2.16) circle (1.6pt) (9.38,-2.52) circle (1.6pt);
\draw[cmp] (10.10,-0.36) -- (10.10,-1.80);\fill (10.10,-0.36) circle (1.6pt) (10.10,-1.80) circle (1.6pt);
\node[left,font=\scriptsize] at (0,0.00) {0};
\node[left,font=\scriptsize] at (0,-0.36) {1};
\node[left,font=\scriptsize] at (0,-0.72) {2};
\node[left,font=\scriptsize] at (0,-1.08) {3};
\node[left,font=\scriptsize] at (0,-1.44) {4};
\node[left,font=\scriptsize] at (0,-1.80) {5};
\node[left,font=\scriptsize] at (0,-2.16) {6};
\node[left,font=\scriptsize] at (0,-2.52) {7};
\node[left,font=\scriptsize] at (0,-2.88) {8};
\node[left,font=\scriptsize] at (0,-3.24) {9};
\node[right,font=\scriptsize] at (10.82,-2.52) {top 3};
\node[right,font=\scriptsize] at (10.82,-2.88) {top 3};
\node[right,font=\scriptsize] at (10.82,-3.24) {top 3};
\node[right,font=\scriptsize] at (10.82,0.00) {bottom 4};
\node[right,font=\scriptsize] at (10.82,-0.36) {bottom 4};
\node[right,font=\scriptsize] at (10.82,-0.72) {bottom 4};
\node[right,font=\scriptsize] at (10.82,-1.08) {bottom 4};
\end{tikzpicture}

%% file: sec_insertion.tex

\providecommand{\Opt}{\mathrm{Opt}}
\providecommand{\minins}{\mathrm{ins}_{\min}}
\providecommand{\maxins}{\mathrm{ins}_{\max}}

\section{All networks of least size, and the median of 13 inputs}\label{sec:insertion}

The searches of Section~\ref{sec:search} decide whether a network of a given size exists.
On $12$ lines they are out of reach for $\g(12;5,6)$. In this section we use
Theorem~\ref{thm:general} in a different way: not to bound a search, but to build the
\emph{complete} list of networks of least size on $n$ lines from the complete list on $n-1$
lines, up to equivalence, when the path and size conditions below hold.

\paragraph{Equivalent networks.}
In this section comparators of both orientations are allowed. Two networks on $n$ lines
are \emph{equivalent} if one is obtained from the other by a sequence of the following
steps:
\begin{enumerate}
\item exchange two adjacent comparators on disjoint pairs of lines;
\item apply one permutation of the lines to the whole network;
\item at a comparator on lines $i,j$, reverse its orientation and exchange
the names $i,j$ in every subsequent comparator.
\end{enumerate}
The first step preserves the function. The second permutes input and output
coordinates. In the third, the values on $i,j$ are exchanged immediately
after the chosen comparator, and the renamed suffix carries this exchange
to the outputs. Thus all three steps preserve size and the selector property.
We write $\Opt(n;t_1,t_2)$ for the set of
$(t_1,t_2,n)$-selectors of size $\g(n;t_1,t_2)$. The \emph{dual} of a network is obtained
by reversing every comparator; it maps $\Opt(n;t_1,t_2)$ onto $\Opt(n;n-t_2,n-t_1)$ and
respects equivalence.

\begin{definition}
Let $B$ be a network on the lines $0,\dots,n-2$. A \emph{minimum insertion of $k$
comparators} into $B$ is a network $M$ on the lines $0,\dots,n-1$ such that exactly $k$
comparators of $M$ touch line $n-1$, each of them puts its smaller value on line $n-1$,
and the other comparators of $M$, in their order, form a network equivalent to $B$ by
exchanges of neighbouring comparators without a common line. A \emph{maximum insertion}
is defined in the same way with the larger value.
\end{definition}

\begin{lemma}[insertion]\label{lem:insertion}
Let $N$ be a $(t_1,t_2,n)$-selector of size $s$ in which the minimum path of some input
has exactly $k$ comparators, and let $t_2 \le n-1$. Then $N$ is equivalent to a minimum
insertion of $k$ comparators into a $(t_1,t_2,n-1)$-selector $B$ of size $s-k$. If
moreover $B'$ is any network equivalent to $B$, then $N$ is equivalent to a minimum
insertion of $k$ comparators into $B'$. The same holds for a maximum path, $t_1 \ge 1$
and $(t_1-1,t_2-1,n-1)$-selectors.
\end{lemma}

\begin{proof}
Let $x$ be the input and follow its minimum token through $N$. Let $c$ be the first
comparator at which the token changes its line, say from $a$ to $a'$. Exchange the names
of $a$ and $a'$ in all comparators after $c$ and reverse $c$. The new network is
equivalent to $N$, and in it the token stays on its line at $c$. Repeating this for the
later comparators of the path we reach a network $N_1$, equivalent to $N$, in which the
token never leaves line $x$. A comparator of $N_1$ touches line $x$ exactly if the token
passes it, so exactly $k$ comparators touch line $x$, and each of them puts the smaller
value on $x$. Rename line $x$ as $n-1$ and the other lines as $0,\dots,n-2$. The
remaining $s-k$ comparators form a network $B$ on $n-1$ lines, and this is the network
constructed in the proof of Lemma~\ref{lem:deletion}; hence $B$ is a
$(t_1,t_2,n-1)$-selector, and $N_1$ is a minimum insertion into $B$.

For the second statement, keep track of the base obtained by removing the
new line. It agrees with the current representative of $B$ up to exchanges
of adjacent disjoint comparators. Such an exchange in the representative
therefore requires no change in the insertion. A global renaming extends by
fixing the new line. For the third step, locate the corresponding comparator
in the insertion, reverse it and transpose its two line names throughout
the suffix, including in comparators with the new line. The new line still
receives the smaller value. This step is well defined up to the allowed
exchanges: moving a disjoint comparator past the chosen comparator leaves
it unaffected by the transposition, and disjoint pairs elsewhere remain
disjoint. Hence the invariant holds at each step and yields an insertion
into $B'$. Duality gives the maximum case.
\end{proof}

So if a list $\mathcal L$ contains at least one network from every equivalence class of
$\Opt(n-1;t_1,t_2)$, then the minimum insertions of $k = \g(n;t_1,t_2) - \g(n-1;t_1,t_2)$
comparators into the members of $\mathcal L$ that are $(t_1,t_2,n)$-selectors contain at
least one network from every equivalence class of those members of $\Opt(n;t_1,t_2)$ that
have a minimum path of exactly $k$ comparators. We write $\minins(\mathcal L)$ for this
set of insertions and $\maxins(\mathcal L)$ for its mirror image.

\paragraph{When is a path of exactly three comparators forced?}
Assume $t_1\le n-4$ and $t_2\ge4$, as in Theorem~\ref{thm:general}.
Let $N \in \Opt(n;t_1,t_2)$ and suppose that
\[
  \g(n;t_1,t_2) = \g(n-1;t_1,t_2) + 3 = \g(n-1;t_1-1,t_2-1) + 3 .
\]
By Lemma~\ref{lem:deletion} no minimum path and no maximum path of $N$ has more than
three comparators, and by Theorem~\ref{thm:general} some path has at least three. Hence
\begin{equation}\label{eq:both}
  \Opt(n;t_1,t_2) \;=\; \minins(\Opt(n-1;t_1,t_2)) \,\cup\, \maxins(\Opt(n-1;t_1-1,t_2-1))
\end{equation}
up to equivalence. The condition holds in the two places where \eqref{eq:both} is used
below, for $(9;4,5)$ and for $(12;5,6)$ with the hypothetical size $28$, and the
differences of three comparators hold in all the steps of the chain; the values are
$\g(8;3,4) = \g(8;4,5) = 16$, $\g(9;4,5) = \g(9;3,4) = 19$,
$\g(10;4,5) = \g(10;5,6) = \g(10;3,4) = 22$ (Section~\ref{sec:tables}), and
$\g(11;4,5) = \g(11;5,6) = 25$ (the lower bounds by Corollary~\ref{cor:gstep}, the upper
bounds by the networks listed at the end of this section).

Using \eqref{eq:both} at every level would require the lists for $(3,4)$ on $9$ and $10$
lines as well, and for these the condition fails on one side. The next statement removes
the second term.

\begin{lemma}\label{lem:side}
Every network in $\Opt(10;4,5)$, in $\Opt(11;4,5)$ and in $\Opt(11;5,6)$ has an input
whose minimum path has exactly three comparators.
\end{lemma}

\begin{proof}
By computation. Program (c) of Section~\ref{sec:search} was run with the limit $2$ on
minimum paths and $3$ on maximum paths and sizes $22$, $25$, $25$. These limits do not
follow from the size, so by the remark after Proposition~\ref{prop:sound} images must not
be merged or pruned regardless of their tokens. In these runs the state is the image
together with, for every line, the numbers of comparators passed by the minimum and by
the maximum tokens on it, and two states are merged only if they agree in all of this up
to a permutation of the lines. No network was found in any of the three cases. Since
$\g(9;4,5) = 19$ and $\g(10;4,5) = \g(10;5,6) = 22$, no minimum path in a network of
the three sets has more than three comparators (Lemma~\ref{lem:deletion}), and the
maximum paths are bounded by three in the same way; so a network of one of these sets
without a minimum path of exactly three comparators would have been found.
\end{proof}
\paragraph{The chain.}
\begin{enumerate}
\item $\Opt(8;3,4)$ is enumerated directly (see below); $\Opt(8;4,5)$ consists of the
  duals. On $8$ lines the insertion method does not apply: there are networks in
  $\Opt(8;3,4)$ in which all minimum paths have at most two comparators, and
  $\g(7;2,3) = 12$, so that maximum paths may have four.
\item $\Opt(9;4,5) = \minins(\Opt(8;4,5)) \cup \maxins(\Opt(8;3,4))$ by \eqref{eq:both}.
\item $\Opt(10;4,5) = \minins(\Opt(9;4,5))$ by Lemma~\ref{lem:side}.
\item By Lemma~\ref{lem:side} again, $\Opt(11;4,5) = \minins(\Opt(10;4,5))$, and
  \[ \Opt(11;5,6) = \minins(\Opt(10;5,6)) , \]
  where $\Opt(10;5,6)$ consists of the duals of $\Opt(10;4,5)$.
\item A $(5,6,12)$-selector with $28$ comparators would be of least size, since
  $\g(12;5,6) \ge 25 + 3$. By \eqref{eq:both} it would be equivalent to a member of
  $\minins(\Opt(11;5,6)) \cup \maxins(\Opt(11;4,5))$.
\end{enumerate}

\paragraph{Programs.}
\emph{Enumeration on $8$ lines.} A depth-first search over sequences of $16$ comparators
in a normal form (comparators sorted by the earliest step at which they can be applied,
first comparator $0{:}1$), in which a beginning is kept only if its image can still be
completed by the remaining number of comparators; this is decided exactly, with a table
of images. The same program confirms that $15$ comparators do not suffice.

\emph{Insertion.} For a base network $B$ and one side, the program runs through all
choices of three comparators on the new line, each given by the other line $j$ and by
the number of comparators of $B$ on line $j$ that precede it. Such a choice is realised
by a network exactly if the precedence relation of $B$ together with the order of the
three new comparators has no cycle, and then the network is unique up to exchanges of
neighbouring comparators without a common line. So every insertion into $B$ in the
sense of the definition arises from exactly one choice. A choice is kept if the network
is a $(t_1,t_2,n)$-selector. Choices in which two consecutive new comparators lie on the
same line $j$ with no comparator of $B$ on $j$ between them are skipped: the second of
the two is redundant, which cannot happen in a network of least size.

\emph{Duplicates.} After each stage the networks are brought into a normal form and
equal ones are dropped. The normal form is the same for equivalent networks only in
part: it never identifies networks that are not equivalent, but it may keep several
members of one class. The lists are therefore complete, and the numbers of networks kept
in Table~\ref{tab:chain} are upper bounds on the numbers of equivalence classes. These
are the numbers of bases that the next stage actually used.

\emph{Numbers of classes.} After the chain had ended, the exact numbers of equivalence
classes in the lists were determined; they are in the last column of
Table~\ref{tab:chain}. For this an exact normal form is needed that is faster than
trying all renamings of the lines. The comparators are arranged in layers, each as
early as possible. The pairs of the first layer are taken in every order and receive
the names $0{:}1$, $2{:}3$, and so on; every other line receives the next free name
when a comparator first uses it, the comparators of a layer being taken in the order of
the names of their lines that are already named; comparators are reversed where needed
as in the definition of equivalence. The least sequence obtained in this way is the normal
form. It is a renaming of the network, so two networks with the same normal form are
equivalent. Conversely, the earliest layers depend only on the precedence of
comparators along the lines. Each allowed step preserves this dependency
graph with unordered inputs and distinguished minimum and maximum outputs
at each comparator. For corresponding orders of the first layer, the labels
of those outputs agree. Each later comparator has at least one previously
labelled input, since otherwise it would belong to the first layer. Within
a layer the least previously assigned input labels are distinct, so they
determine the same order in both networks. Fresh labels are therefore
introduced in the same order, and the smaller and larger labels of each
pair go to the minimum and maximum outputs, respectively. Induction gives
identical sequences for corresponding first-layer orders and hence equal
least sequences.

On $8$ lines and on samples of the other lists this procedure agreed with
exhaustive renaming. In addition, a separate program computes for
every network a value that depends only on its class (the comparators, with their two
unordered inputs and their two distinguished outputs, are coloured by repeated
refinement in both directions, once for each input line marked): these values are
pairwise different on the representatives of each of the lists, so the representatives
are pairwise not equivalent. Since the lists are complete, the last column gives the
numbers of equivalence classes of the sets $\Opt$ themselves. In particular, the
$23\,570$ retained networks in $\Opt(11;5,6)$ represent exactly $6\,022$
equivalence classes of optimal median networks on $11$ inputs.

\begin{table}[ht]
\centering
\footnotesize
\setlength{\tabcolsep}{4pt}
\begin{tabular}{@{}llrrrr@{}}
\toprule
list & obtained from & bases & extend & networks kept & classes \\
\midrule
$\Opt(8;3,4)$ & enumeration & & & $3\,972\,374$ & $2\,510\,012$ \\
$\Opt(9;4,5)$ & $\minins$, $\maxins$ ($8$ lines) & $2 \times 3\,972\,374$ & $2 \times 2\,475\,790$ & $13\,280\,741$ & $5\,031\,780$ \\
$\Opt(10;4,5)$ & $\minins(\Opt(9;4,5))$ & $13\,280\,741$ & $3\,697\,042$ & $10\,398\,842$ & $3\,625\,869$ \\
$\Opt(11;4,5)$ & $\minins(\Opt(10;4,5))$ & $10\,398\,842$ & $5\,756\,755$ & $137\,350\,095$ & $17\,911\,740$ \\
$\Opt(11;5,6)$ & $\minins(\Opt(10;5,6))$ & $10\,398\,842$ & $35\,887$ & $23\,570$ & $6\,022$ \\
size $28$, $(5,6)$, $12$ lines & $\minins(\Opt(11;5,6))$ & $23\,570$ & $0$ & $0$ & $0$ \\
size $28$, $(5,6)$, $12$ lines & $\maxins(\Opt(11;4,5))$ & $137\,350\,095$ & $0$ & $0$ & $0$ \\
\bottomrule
\end{tabular}
\caption{The chain of lists. ``Extend'' counts the bases with at least one insertion
that is a selector of the required kind; ``networks kept'' counts networks after dropping
duplicates by the fast normal form; ``classes'' is the exact number of equivalence classes
among them.}
\label{tab:chain}
\end{table}

\paragraph{Checks.}
On $6$ and on $7$ lines the complete lists were computed in both ways, by enumeration and
by insertion from the list one level below, and reduced with an exact normal form (all
renamings of the lines): $2\,408$ classes in $\Opt(6;2,3)$ and $45\,894$ in
$\Opt(7;3,4)$, the same sets in both ways. The enumeration on $8$ lines was repeated
split into $27$ parts, with the same list. Networks known beforehand, a $22$-comparator
network for $(4,5)$ on $10$ lines found by the search of Section~\ref{sec:search} and
the five networks on $9$ lines obtained from it by Lemma~\ref{lem:deletion}, are in the
lists. A second insertion program, written by a language model from a description in
prose without access to ours, gave the same networks on all bases of $6$ lines and on
$3\,000$ bases of $9$ lines. Then every step of the chain was repeated with this second
program, on all bases: the numbers of bases, of bases that extend and of networks are
those of Table~\ref{tab:chain} in every row, and after the normal form the lists are
equal. In particular the second program also finds no network in the last two rows.
A second enumeration program, written in the same way, gave $36\,621\,857$ networks on
$8$ lines; with the exact normal form both lists consist of the same $2\,510\,012$
classes, so $\Opt(8;3,4)$ has exactly $2\,510\,012$ equivalence classes. The conditions on
the paths in Lemma~\ref{lem:side} were decided again by a second program for states with
tokens, written by a language model that was given the rules for discarding states but
not our program; it agrees with ours on the three cases of the lemma and on $13$ further
cases, and every network it reports was checked separately. The original
second program used only a hash to identify visited states and included
an undefined bit shift. During revision we corrected the shift and required
equality of the projected images and all active tokens after a hash match.
All $16$ completed cases gave the same answers on rerunning this version.

\paragraph{Result.}
\begin{theorem}\label{thm:g12}
$\g(12;5,6) = \g(12;6,7) = 29$.
\end{theorem}

\begin{proof}
By step~5 of the chain a $(5,6,12)$-selector with $28$ comparators would be equivalent
to a member of $\minins(\Opt(11;5,6)) \cup \maxins(\Opt(11;4,5))$, and both sets are
empty (the last two rows of Table~\ref{tab:chain}). Hence $\g(12;5,6) \ge 29$. A
$(5,6,12)$-selector with $29$ comparators is listed below. The dual gives
$\g(12;6,7) = \g(12;5,6)$.
\end{proof}

\begin{corollary}\label{cor:median13}
A median network for $13$ inputs needs exactly $32$ comparators.
\end{corollary}

\begin{proof}
By Proposition~\ref{prop:median} the least size is $\g(13;6,7)$, and by
Corollary~\ref{cor:gstep} and Theorem~\ref{thm:g12}
$\g(13;6,7) \ge \min\{\g(12;6,7), \g(12;5,6)\} + 3 = 32$. A median network for $13$ inputs
with $32$ comparators is known~\cite{dobbelaere}; we checked it again on all zero-one
inputs.
\end{proof}

Unlike the other lower bounds of this paper, Theorem~\ref{thm:g12} has no certificate
that a small program can replay: it rests on the completeness of the lists, that is, on
Lemma~\ref{lem:insertion}, on the two computations of Lemma~\ref{lem:side} and of the
enumeration on $8$ lines, and on the agreement of two programs at every step.

\paragraph{Networks.}
The following networks were checked on all zero-one inputs of the two weights by two
separate programs. The first is obtained from the median network for $13$ inputs
of~\cite{dobbelaere} by deleting one input as the largest (Lemma~\ref{lem:deletion}); the
other two are the first members of our lists.
\begin{description}
\item[$(5,6)$ on $12$ lines, 29 comparators:] {\raggedright\ttfamily\footnotesize 0:1 2:3 4:5 6:7 9:10 0:8 2:4 3:5 6:9 7:10 0:6 1:7 3:4 8:9 2:6 3:9 4:8 5:10 1:3 4:6 7:8 3:11 5:6 3:5 6:11 5:7 6:9 5:6 6:7\par}
\item[$(4,5)$ on $11$ lines, 25 comparators:] {\raggedright\ttfamily\footnotesize 0:4 1:7 2:5 3:6 0:1 4:7 5:6 0:5 4:8 6:7 5:9 4:5 8:9 2:5 6:9 1:2 5:10 2:8 3:8 2:3 8:10 3:5 5:8 5:6 6:8\par}
\item[$(5,6)$ on $11$ lines, 25 comparators:] {\raggedright\ttfamily\footnotesize 0:4 1:5 2:7 3:6 0:3 1:2 4:6 5:7 2:8 3:9 4:5 0:2 1:3 6:8 7:9 2:10 6:7 7:10 3:7 3:4 5:7 2:4 4:5 5:6 4:5\par}
\end{description}

%% file: app_networks.tex
\begin{description}
\item[$(5,10)$, 20 comparators:] {\raggedright\ttfamily\footnotesize 5:7 2:4 3:8 1:6 0:9 4:6 3:5 4:7 2:5 0:2 7:9 1:3 6:8 3:5 4:6 2:3 6:7 5:6 3:4 4:5\par}
\item[$(6,11)$, 23 comparators:] {\raggedright\ttfamily\footnotesize 2:3 4:7 8:9 0:5 1:2 0:4 5:7 2:5 3:4 0:1 1:6 4:7 2:8 8:10 6:10 2:3 1:8 5:9 6:8 4:5 4:8 3:6 4:6\par}
\item[$(7,12)$, 26 comparators:] {\raggedright\ttfamily\footnotesize 1:4 7:10 3:6 5:8 9:11 0:2 7:9 2:4 10:11 0:1 1:9 2:10 4:11 0:7 4:10 1:7 1:3 5:7 4:6 8:9 2:3 2:8 4:8 3:7 3:5 4:5\par}
\item[$(6,12)$, 26 comparators:] {\raggedright\ttfamily\footnotesize 3:7 4:8 9:10 1:2 1:3 8:10 2:7 4:9 2:3 8:9 2:4 7:9 1:8 3:10 5:7 4:6 3:11 0:8 0:3 8:11 4:5 6:7 5:8 3:6 5:6 3:8\par}
\item[$(8,13)$, 29 comparators:] {\raggedright\ttfamily\footnotesize 6:12 3:9 1:10 0:4 4:12 1:3 7:11 9:10 9:12 3:9 0:6 6:10 3:7 2:11 9:11 0:3 4:6 2:4 4:7 1:2 3:5 6:9 2:8 2:3 3:4 4:6 5:8 3:5 4:5\par}
\item[$(4,13)$, 29 comparators:] {\raggedright\ttfamily\footnotesize 8:12 4:9 6:11 2:5 9:12 5:11 11:12 5:9 7:11 0:9 9:11 8:10 1:3 9:10 3:11 2:3 1:7 0:7 7:9 3:9 2:10 9:10 5:9 3:8 4:6 4:10 6:8 8:9 8:12\par}
\item[$(4,14)$, 32 comparators:] {\raggedright\ttfamily\footnotesize 9:10 3:6 8:11 0:7 6:10 7:11 0:8 3:9 10:11 4:12 10:13 2:5 12:13 6:9 7:8 1:12 5:12 1:2 2:5 8:9 9:12 4:9 11:13 9:11 2:3 0:3 5:8 7:9 8:9 9:10 6:10 3:11\par}
\item[$(5,14)$, 32 comparators:] {\raggedright\ttfamily\footnotesize 12:13 0:1 0:12 2:3 2:12 0:2 4:5 6:7 8:9 1:3 4:6 5:9 4:12 6:8 2:8 6:12 10:12 8:11 8:10 7:12 11:13 3:13 9:12 3:7 3:5 5:10 1:5 5:9 5:11 7:9 10:11 7:10\par}
\end{description}

%% file: app_figs.tex
\begin{figure}[ht]
\centering
\begin{tikzpicture}[wire/.style={line width=0.4pt},cmp/.style={line width=0.7pt}]
\draw[wire] (0,0.00) -- (8.60,0.00);
\draw[wire] (0,-0.30) -- (8.60,-0.30);
\draw[wire] (0,-0.60) -- (8.60,-0.60);
\draw[wire] (0,-0.90) -- (8.60,-0.90);
\draw[wire] (0,-1.20) -- (8.60,-1.20);
\draw[wire] (0,-1.50) -- (8.60,-1.50);
\draw[wire] (0,-1.80) -- (8.60,-1.80);
\draw[wire] (0,-2.10) -- (8.60,-2.10);
\draw[wire] (0,-2.40) -- (8.60,-2.40);
\draw[wire] (0,-2.70) -- (8.60,-2.70);
\draw[wire] (0,-3.00) -- (8.60,-3.00);
\draw[cmp] (0.50,-0.60) -- (0.50,-0.90);\fill (0.50,-0.60) circle (1.6pt) (0.50,-0.90) circle (1.6pt);
\draw[cmp] (0.50,-1.20) -- (0.50,-2.10);\fill (0.50,-1.20) circle (1.6pt) (0.50,-2.10) circle (1.6pt);
\draw[cmp] (0.50,-2.40) -- (0.50,-2.70);\fill (0.50,-2.40) circle (1.6pt) (0.50,-2.70) circle (1.6pt);
\draw[cmp] (0.86,0.00) -- (0.86,-1.50);\fill (0.86,0.00) circle (1.6pt) (0.86,-1.50) circle (1.6pt);
\draw[cmp] (1.44,-0.30) -- (1.44,-0.60);\fill (1.44,-0.30) circle (1.6pt) (1.44,-0.60) circle (1.6pt);
\draw[cmp] (1.44,-1.50) -- (1.44,-2.10);\fill (1.44,-1.50) circle (1.6pt) (1.44,-2.10) circle (1.6pt);
\draw[cmp] (1.80,0.00) -- (1.80,-1.20);\fill (1.80,0.00) circle (1.6pt) (1.80,-1.20) circle (1.6pt);
\draw[cmp] (2.38,-0.60) -- (2.38,-1.50);\fill (2.38,-0.60) circle (1.6pt) (2.38,-1.50) circle (1.6pt);
\draw[cmp] (2.38,0.00) -- (2.38,-0.30);\fill (2.38,0.00) circle (1.6pt) (2.38,-0.30) circle (1.6pt);
\draw[cmp] (2.74,-0.90) -- (2.74,-1.20);\fill (2.74,-0.90) circle (1.6pt) (2.74,-1.20) circle (1.6pt);
\draw[cmp] (3.32,-0.30) -- (3.32,-1.80);\fill (3.32,-0.30) circle (1.6pt) (3.32,-1.80) circle (1.6pt);
\draw[cmp] (3.68,-1.20) -- (3.68,-2.10);\fill (3.68,-1.20) circle (1.6pt) (3.68,-2.10) circle (1.6pt);
\draw[cmp] (4.04,-0.60) -- (4.04,-2.40);\fill (4.04,-0.60) circle (1.6pt) (4.04,-2.40) circle (1.6pt);
\draw[cmp] (4.40,-1.50) -- (4.40,-2.70);\fill (4.40,-1.50) circle (1.6pt) (4.40,-2.70) circle (1.6pt);
\draw[cmp] (4.98,-2.40) -- (4.98,-3.00);\fill (4.98,-2.40) circle (1.6pt) (4.98,-3.00) circle (1.6pt);
\draw[cmp] (4.98,-0.60) -- (4.98,-0.90);\fill (4.98,-0.60) circle (1.6pt) (4.98,-0.90) circle (1.6pt);
\draw[cmp] (4.98,-1.20) -- (4.98,-1.50);\fill (4.98,-1.20) circle (1.6pt) (4.98,-1.50) circle (1.6pt);
\draw[cmp] (5.56,-1.80) -- (5.56,-3.00);\fill (5.56,-1.80) circle (1.6pt) (5.56,-3.00) circle (1.6pt);
\draw[cmp] (5.92,-0.30) -- (5.92,-2.40);\fill (5.92,-0.30) circle (1.6pt) (5.92,-2.40) circle (1.6pt);
\draw[cmp] (6.50,-1.80) -- (6.50,-2.40);\fill (6.50,-1.80) circle (1.6pt) (6.50,-2.40) circle (1.6pt);
\draw[cmp] (7.08,-1.20) -- (7.08,-2.40);\fill (7.08,-1.20) circle (1.6pt) (7.08,-2.40) circle (1.6pt);
\draw[cmp] (7.44,-0.90) -- (7.44,-1.80);\fill (7.44,-0.90) circle (1.6pt) (7.44,-1.80) circle (1.6pt);
\draw[cmp] (8.02,-1.20) -- (8.02,-1.80);\fill (8.02,-1.20) circle (1.6pt) (8.02,-1.80) circle (1.6pt);
\node[left,font=\scriptsize] at (0,0.00) {0};
\node[left,font=\scriptsize] at (0,-0.30) {1};
\node[left,font=\scriptsize] at (0,-0.60) {2};
\node[left,font=\scriptsize] at (0,-0.90) {3};
\node[left,font=\scriptsize] at (0,-1.20) {4};
\node[left,font=\scriptsize] at (0,-1.50) {5};
\node[left,font=\scriptsize] at (0,-1.80) {6};
\node[left,font=\scriptsize] at (0,-2.10) {7};
\node[left,font=\scriptsize] at (0,-2.40) {8};
\node[left,font=\scriptsize] at (0,-2.70) {9};
\node[left,font=\scriptsize] at (0,-3.00) {10};
\node[right,font=\scriptsize] at (8.60,-1.50) {top};
\node[right,font=\scriptsize] at (8.60,-1.80) {top};
\node[right,font=\scriptsize] at (8.60,-2.10) {top};
\node[right,font=\scriptsize] at (8.60,-2.40) {top};
\node[right,font=\scriptsize] at (8.60,-2.70) {top};
\node[right,font=\scriptsize] at (8.60,-3.00) {top};
\end{tikzpicture}
\caption{The $(6,11)$-selector with 23 comparators of Appendix~\ref{app:networks}. The 6 largest values end on the lines marked ``top''.}
\label{fig:app6_11}
\end{figure}
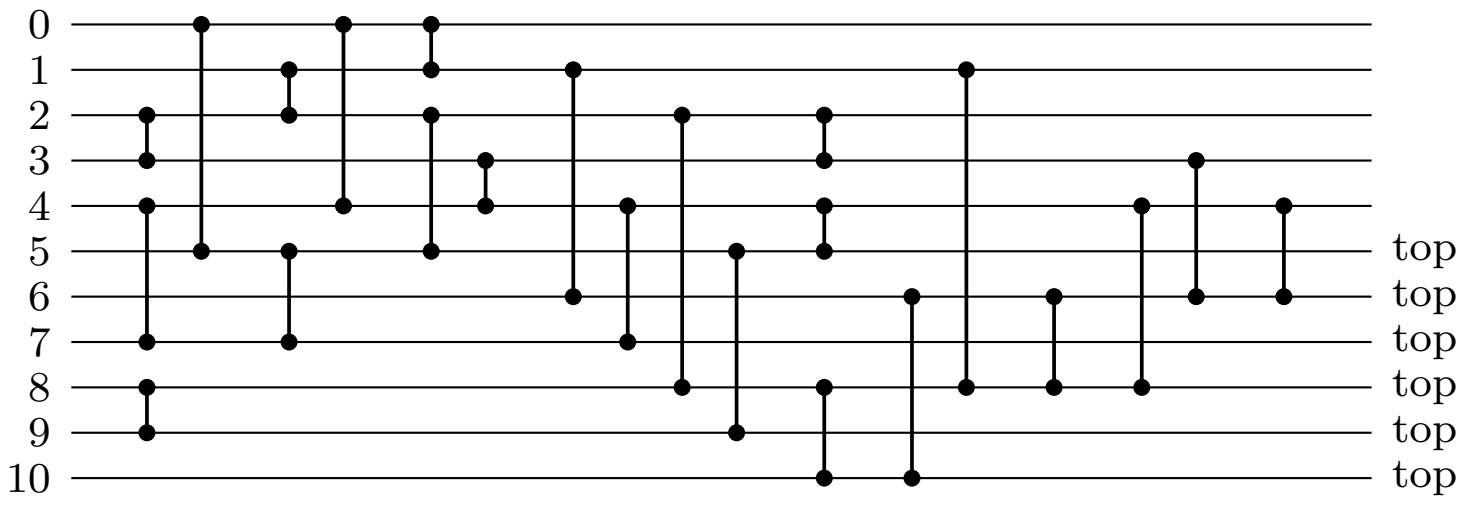

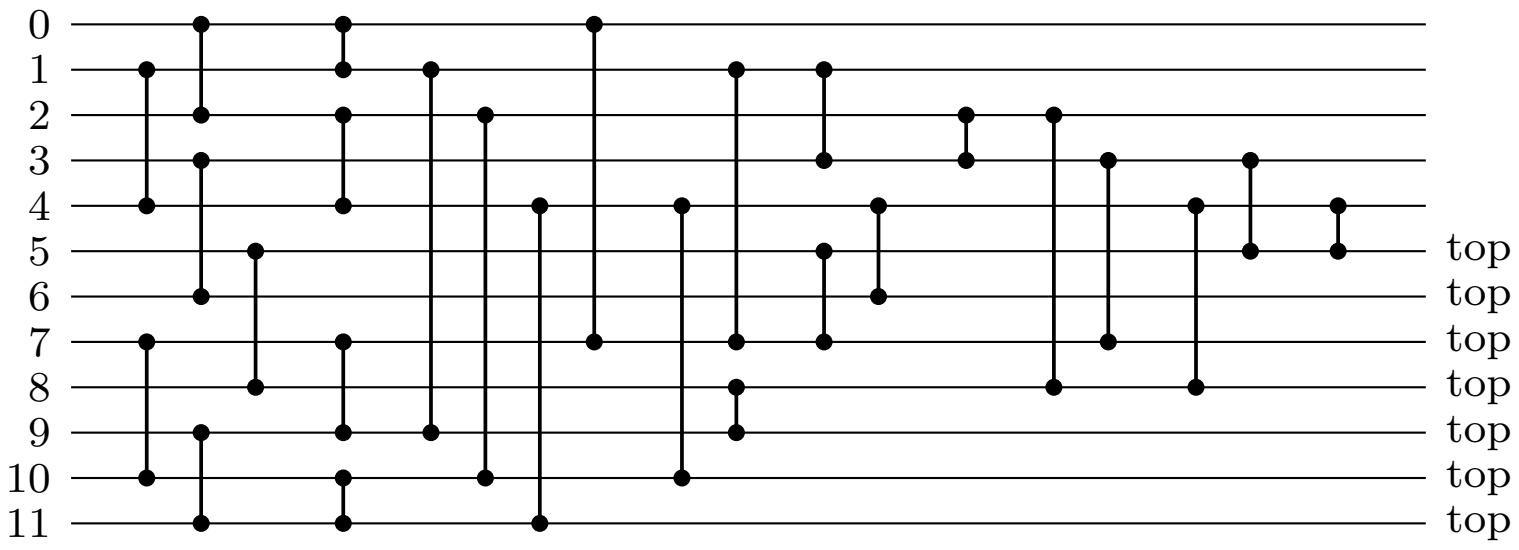
\begin{figure}[ht]
\centering
\begin{tikzpicture}[wire/.style={line width=0.4pt},cmp/.style={line width=0.7pt}]
\draw[wire] (0,0.00) -- (8.96,0.00);
\draw[wire] (0,-0.30) -- (8.96,-0.30);
\draw[wire] (0,-0.60) -- (8.96,-0.60);
\draw[wire] (0,-0.90) -- (8.96,-0.90);
\draw[wire] (0,-1.20) -- (8.96,-1.20);
\draw[wire] (0,-1.50) -- (8.96,-1.50);
\draw[wire] (0,-1.80) -- (8.96,-1.80);
\draw[wire] (0,-2.10) -- (8.96,-2.10);
\draw[wire] (0,-2.40) -- (8.96,-2.40);
\draw[wire] (0,-2.70) -- (8.96,-2.70);
\draw[wire] (0,-3.00) -- (8.96,-3.00);
\draw[wire] (0,-3.30) -- (8.96,-3.30);
\draw[cmp] (0.50,-0.30) -- (0.50,-1.20);\fill (0.50,-0.30) circle (1.6pt) (0.50,-1.20) circle (1.6pt);
\draw[cmp] (0.50,-2.10) -- (0.50,-3.00);\fill (0.50,-2.10) circle (1.6pt) (0.50,-3.00) circle (1.6pt);
\draw[cmp] (0.86,-0.90) -- (0.86,-1.80);\fill (0.86,-0.90) circle (1.6pt) (0.86,-1.80) circle (1.6pt);
\draw[cmp] (0.86,-2.70) -- (0.86,-3.30);\fill (0.86,-2.70) circle (1.6pt) (0.86,-3.30) circle (1.6pt);
\draw[cmp] (0.86,0.00) -- (0.86,-0.60);\fill (0.86,0.00) circle (1.6pt) (0.86,-0.60) circle (1.6pt);
\draw[cmp] (1.22,-1.50) -- (1.22,-2.40);\fill (1.22,-1.50) circle (1.6pt) (1.22,-2.40) circle (1.6pt);
\draw[cmp] (1.80,-2.10) -- (1.80,-2.70);\fill (1.80,-2.10) circle (1.6pt) (1.80,-2.70) circle (1.6pt);
\draw[cmp] (1.80,-0.60) -- (1.80,-1.20);\fill (1.80,-0.60) circle (1.6pt) (1.80,-1.20) circle (1.6pt);
\draw[cmp] (1.80,-3.00) -- (1.80,-3.30);\fill (1.80,-3.00) circle (1.6pt) (1.80,-3.30) circle (1.6pt);
\draw[cmp] (1.80,0.00) -- (1.80,-0.30);\fill (1.80,0.00) circle (1.6pt) (1.80,-0.30) circle (1.6pt);
\draw[cmp] (2.38,-0.30) -- (2.38,-2.70);\fill (2.38,-0.30) circle (1.6pt) (2.38,-2.70) circle (1.6pt);
\draw[cmp] (2.74,-0.60) -- (2.74,-3.00);\fill (2.74,-0.60) circle (1.6pt) (2.74,-3.00) circle (1.6pt);
\draw[cmp] (3.10,-1.20) -- (3.10,-3.30);\fill (3.10,-1.20) circle (1.6pt) (3.10,-3.30) circle (1.6pt);
\draw[cmp] (3.46,0.00) -- (3.46,-2.10);\fill (3.46,0.00) circle (1.6pt) (3.46,-2.10) circle (1.6pt);
\draw[cmp] (4.04,-1.20) -- (4.04,-3.00);\fill (4.04,-1.20) circle (1.6pt) (4.04,-3.00) circle (1.6pt);
\draw[cmp] (4.40,-0.30) -- (4.40,-2.10);\fill (4.40,-0.30) circle (1.6pt) (4.40,-2.10) circle (1.6pt);
\draw[cmp] (4.40,-2.40) -- (4.40,-2.70);\fill (4.40,-2.40) circle (1.6pt) (4.40,-2.70) circle (1.6pt);
\draw[cmp] (4.98,-0.30) -- (4.98,-0.90);\fill (4.98,-0.30) circle (1.6pt) (4.98,-0.90) circle (1.6pt);
\draw[cmp] (4.98,-1.50) -- (4.98,-2.10);\fill (4.98,-1.50) circle (1.6pt) (4.98,-2.10) circle (1.6pt);
\draw[cmp] (5.34,-1.20) -- (5.34,-1.80);\fill (5.34,-1.20) circle (1.6pt) (5.34,-1.80) circle (1.6pt);
\draw[cmp] (5.92,-0.60) -- (5.92,-0.90);\fill (5.92,-0.60) circle (1.6pt) (5.92,-0.90) circle (1.6pt);
\draw[cmp] (6.50,-0.60) -- (6.50,-2.40);\fill (6.50,-0.60) circle (1.6pt) (6.50,-2.40) circle (1.6pt);
\draw[cmp] (6.86,-0.90) -- (6.86,-2.10);\fill (6.86,-0.90) circle (1.6pt) (6.86,-2.10) circle (1.6pt);
\draw[cmp] (7.44,-1.20) -- (7.44,-2.40);\fill (7.44,-1.20) circle (1.6pt) (7.44,-2.40) circle (1.6pt);
\draw[cmp] (7.80,-0.90) -- (7.80,-1.50);\fill (7.80,-0.90) circle (1.6pt) (7.80,-1.50) circle (1.6pt);
\draw[cmp] (8.38,-1.20) -- (8.38,-1.50);\fill (8.38,-1.20) circle (1.6pt) (8.38,-1.50) circle (1.6pt);
\node[left,font=\scriptsize] at (0,0.00) {0};
\node[left,font=\scriptsize] at (0,-0.30) {1};
\node[left,font=\scriptsize] at (0,-0.60) {2};
\node[left,font=\scriptsize] at (0,-0.90) {3};
\node[left,font=\scriptsize] at (0,-1.20) {4};
\node[left,font=\scriptsize] at (0,-1.50) {5};
\node[left,font=\scriptsize] at (0,-1.80) {6};
\node[left,font=\scriptsize] at (0,-2.10) {7};
\node[left,font=\scriptsize] at (0,-2.40) {8};
\node[left,font=\scriptsize] at (0,-2.70) {9};
\node[left,font=\scriptsize] at (0,-3.00) {10};
\node[left,font=\scriptsize] at (0,-3.30) {11};
\node[right,font=\scriptsize] at (8.96,-1.50) {top};
\node[right,font=\scriptsize] at (8.96,-1.80) {top};
\node[right,font=\scriptsize] at (8.96,-2.10) {top};
\node[right,font=\scriptsize] at (8.96,-2.40) {top};
\node[right,font=\scriptsize] at (8.96,-2.70) {top};
\node[right,font=\scriptsize] at (8.96,-3.00) {top};
\node[right,font=\scriptsize] at (8.96,-3.30) {top};
\end{tikzpicture}
\caption{The $(7,12)$-selector with 26 comparators of Appendix~\ref{app:networks}. The 7 largest values end on the lines marked ``top''.}
\label{fig:app7_12}
\end{figure}

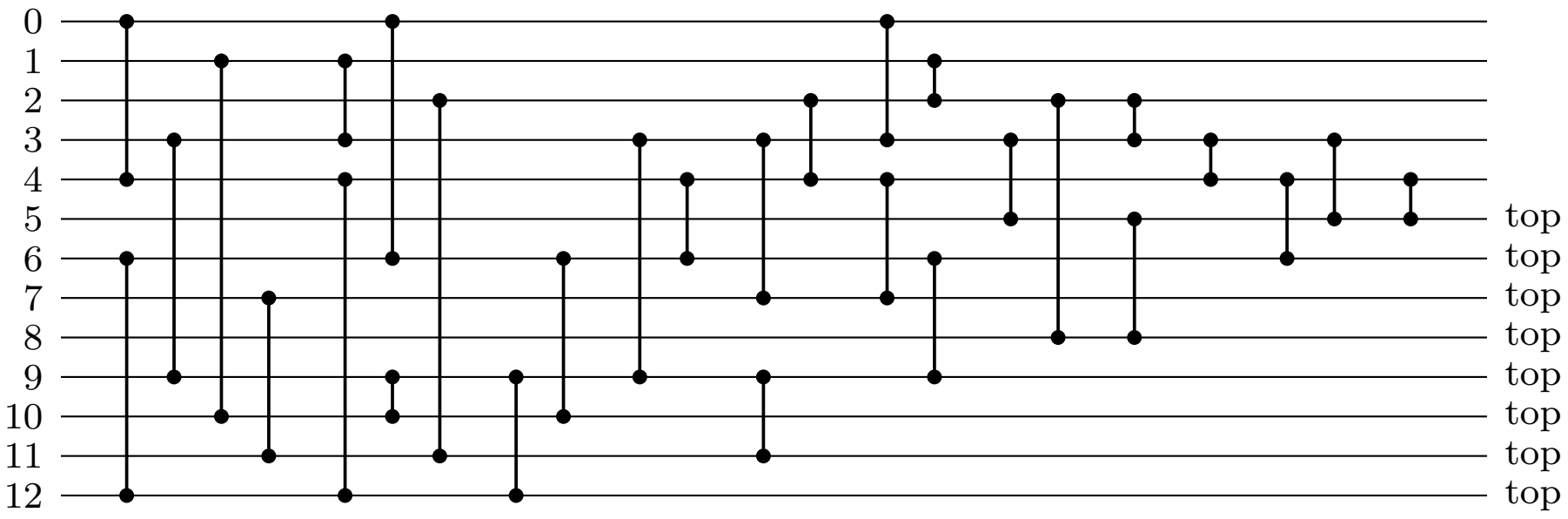
\begin{figure}[ht]
\centering
\begin{tikzpicture}[wire/.style={line width=0.4pt},cmp/.style={line width=0.7pt}]
\draw[wire] (0,0.00) -- (10.84,0.00);
\draw[wire] (0,-0.30) -- (10.84,-0.30);
\draw[wire] (0,-0.60) -- (10.84,-0.60);
\draw[wire] (0,-0.90) -- (10.84,-0.90);
\draw[wire] (0,-1.20) -- (10.84,-1.20);
\draw[wire] (0,-1.50) -- (10.84,-1.50);
\draw[wire] (0,-1.80) -- (10.84,-1.80);
\draw[wire] (0,-2.10) -- (10.84,-2.10);
\draw[wire] (0,-2.40) -- (10.84,-2.40);
\draw[wire] (0,-2.70) -- (10.84,-2.70);
\draw[wire] (0,-3.00) -- (10.84,-3.00);
\draw[wire] (0,-3.30) -- (10.84,-3.30);
\draw[wire] (0,-3.60) -- (10.84,-3.60);
\draw[cmp] (0.50,-1.80) -- (0.50,-3.60);\fill (0.50,-1.80) circle (1.6pt) (0.50,-3.60) circle (1.6pt);
\draw[cmp] (0.50,0.00) -- (0.50,-1.20);\fill (0.50,0.00) circle (1.6pt) (0.50,-1.20) circle (1.6pt);
\draw[cmp] (0.86,-0.90) -- (0.86,-2.70);\fill (0.86,-0.90) circle (1.6pt) (0.86,-2.70) circle (1.6pt);
\draw[cmp] (1.22,-0.30) -- (1.22,-3.00);\fill (1.22,-0.30) circle (1.6pt) (1.22,-3.00) circle (1.6pt);
\draw[cmp] (1.58,-2.10) -- (1.58,-3.30);\fill (1.58,-2.10) circle (1.6pt) (1.58,-3.30) circle (1.6pt);
\draw[cmp] (2.16,-1.20) -- (2.16,-3.60);\fill (2.16,-1.20) circle (1.6pt) (2.16,-3.60) circle (1.6pt);
\draw[cmp] (2.16,-0.30) -- (2.16,-0.90);\fill (2.16,-0.30) circle (1.6pt) (2.16,-0.90) circle (1.6pt);
\draw[cmp] (2.52,-2.70) -- (2.52,-3.00);\fill (2.52,-2.70) circle (1.6pt) (2.52,-3.00) circle (1.6pt);
\draw[cmp] (2.52,0.00) -- (2.52,-1.80);\fill (2.52,0.00) circle (1.6pt) (2.52,-1.80) circle (1.6pt);
\draw[cmp] (2.88,-0.60) -- (2.88,-3.30);\fill (2.88,-0.60) circle (1.6pt) (2.88,-3.30) circle (1.6pt);
\draw[cmp] (3.46,-2.70) -- (3.46,-3.60);\fill (3.46,-2.70) circle (1.6pt) (3.46,-3.60) circle (1.6pt);
\draw[cmp] (3.82,-1.80) -- (3.82,-3.00);\fill (3.82,-1.80) circle (1.6pt) (3.82,-3.00) circle (1.6pt);
\draw[cmp] (4.40,-0.90) -- (4.40,-2.70);\fill (4.40,-0.90) circle (1.6pt) (4.40,-2.70) circle (1.6pt);
\draw[cmp] (4.76,-1.20) -- (4.76,-1.80);\fill (4.76,-1.20) circle (1.6pt) (4.76,-1.80) circle (1.6pt);
\draw[cmp] (5.34,-0.90) -- (5.34,-2.10);\fill (5.34,-0.90) circle (1.6pt) (5.34,-2.10) circle (1.6pt);
\draw[cmp] (5.34,-2.70) -- (5.34,-3.30);\fill (5.34,-2.70) circle (1.6pt) (5.34,-3.30) circle (1.6pt);
\draw[cmp] (5.70,-0.60) -- (5.70,-1.20);\fill (5.70,-0.60) circle (1.6pt) (5.70,-1.20) circle (1.6pt);
\draw[cmp] (6.28,0.00) -- (6.28,-0.90);\fill (6.28,0.00) circle (1.6pt) (6.28,-0.90) circle (1.6pt);
\draw[cmp] (6.28,-1.20) -- (6.28,-2.10);\fill (6.28,-1.20) circle (1.6pt) (6.28,-2.10) circle (1.6pt);
\draw[cmp] (6.64,-0.30) -- (6.64,-0.60);\fill (6.64,-0.30) circle (1.6pt) (6.64,-0.60) circle (1.6pt);
\draw[cmp] (6.64,-1.80) -- (6.64,-2.70);\fill (6.64,-1.80) circle (1.6pt) (6.64,-2.70) circle (1.6pt);
\draw[cmp] (7.22,-0.90) -- (7.22,-1.50);\fill (7.22,-0.90) circle (1.6pt) (7.22,-1.50) circle (1.6pt);
\draw[cmp] (7.58,-0.60) -- (7.58,-2.40);\fill (7.58,-0.60) circle (1.6pt) (7.58,-2.40) circle (1.6pt);
\draw[cmp] (8.16,-0.60) -- (8.16,-0.90);\fill (8.16,-0.60) circle (1.6pt) (8.16,-0.90) circle (1.6pt);
\draw[cmp] (8.16,-1.50) -- (8.16,-2.40);\fill (8.16,-1.50) circle (1.6pt) (8.16,-2.40) circle (1.6pt);
\draw[cmp] (8.74,-0.90) -- (8.74,-1.20);\fill (8.74,-0.90) circle (1.6pt) (8.74,-1.20) circle (1.6pt);
\draw[cmp] (9.32,-1.20) -- (9.32,-1.80);\fill (9.32,-1.20) circle (1.6pt) (9.32,-1.80) circle (1.6pt);
\draw[cmp] (9.68,-0.90) -- (9.68,-1.50);\fill (9.68,-0.90) circle (1.6pt) (9.68,-1.50) circle (1.6pt);
\draw[cmp] (10.26,-1.20) -- (10.26,-1.50);\fill (10.26,-1.20) circle (1.6pt) (10.26,-1.50) circle (1.6pt);
\node[left,font=\scriptsize] at (0,0.00) {0};
\node[left,font=\scriptsize] at (0,-0.30) {1};
\node[left,font=\scriptsize] at (0,-0.60) {2};
\node[left,font=\scriptsize] at (0,-0.90) {3};
\node[left,font=\scriptsize] at (0,-1.20) {4};
\node[left,font=\scriptsize] at (0,-1.50) {5};
\node[left,font=\scriptsize] at (0,-1.80) {6};
\node[left,font=\scriptsize] at (0,-2.10) {7};
\node[left,font=\scriptsize] at (0,-2.40) {8};
\node[left,font=\scriptsize] at (0,-2.70) {9};
\node[left,font=\scriptsize] at (0,-3.00) {10};
\node[left,font=\scriptsize] at (0,-3.30) {11};
\node[left,font=\scriptsize] at (0,-3.60) {12};
\node[right,font=\scriptsize] at (10.84,-1.50) {top};
\node[right,font=\scriptsize] at (10.84,-1.80) {top};
\node[right,font=\scriptsize] at (10.84,-2.10) {top};
\node[right,font=\scriptsize] at (10.84,-2.40) {top};
\node[right,font=\scriptsize] at (10.84,-2.70) {top};
\node[right,font=\scriptsize] at (10.84,-3.00) {top};
\node[right,font=\scriptsize] at (10.84,-3.30) {top};
\node[right,font=\scriptsize] at (10.84,-3.60) {top};
\end{tikzpicture}
\caption{The $(8,13)$-selector with 29 comparators of Appendix~\ref{app:networks}. The 8 largest values end on the lines marked ``top''.}
\label{fig:app8_13}
\end{figure}

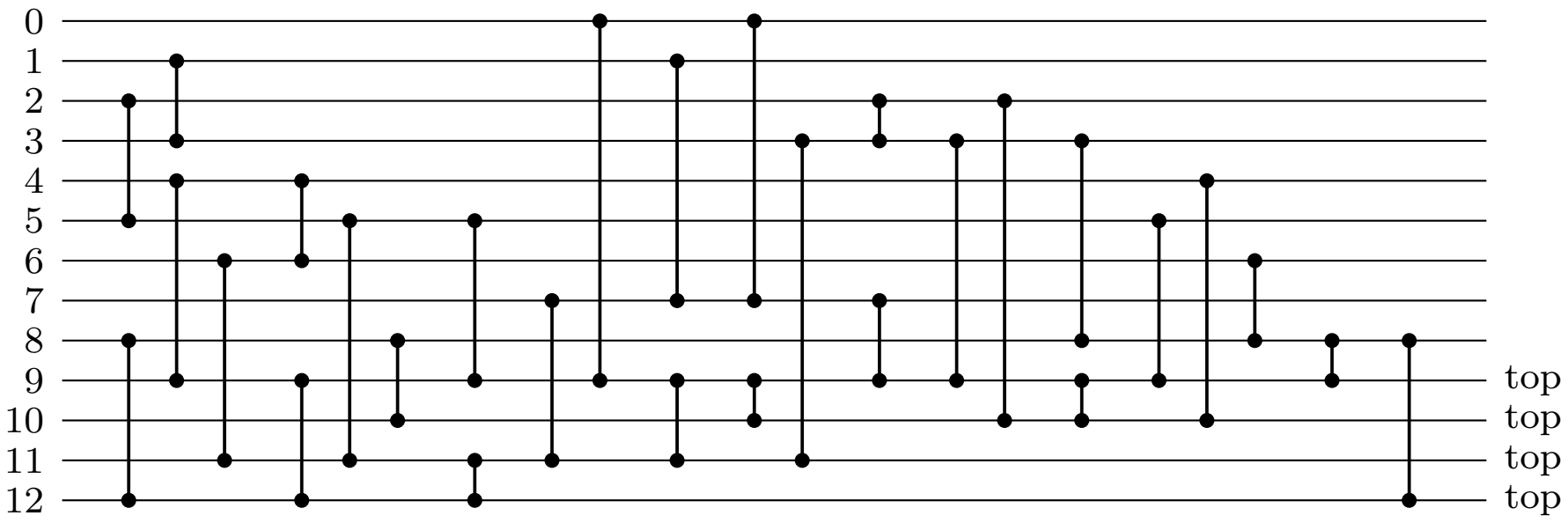
\begin{figure}[ht]
\centering
\begin{tikzpicture}[wire/.style={line width=0.4pt},cmp/.style={line width=0.7pt}]
\draw[wire] (0,0.00) -- (10.70,0.00);
\draw[wire] (0,-0.30) -- (10.70,-0.30);
\draw[wire] (0,-0.60) -- (10.70,-0.60);
\draw[wire] (0,-0.90) -- (10.70,-0.90);
\draw[wire] (0,-1.20) -- (10.70,-1.20);
\draw[wire] (0,-1.50) -- (10.70,-1.50);
\draw[wire] (0,-1.80) -- (10.70,-1.80);
\draw[wire] (0,-2.10) -- (10.70,-2.10);
\draw[wire] (0,-2.40) -- (10.70,-2.40);
\draw[wire] (0,-2.70) -- (10.70,-2.70);
\draw[wire] (0,-3.00) -- (10.70,-3.00);
\draw[wire] (0,-3.30) -- (10.70,-3.30);
\draw[wire] (0,-3.60) -- (10.70,-3.60);
\draw[cmp] (0.50,-2.40) -- (0.50,-3.60);\fill (0.50,-2.40) circle (1.6pt) (0.50,-3.60) circle (1.6pt);
\draw[cmp] (0.50,-0.60) -- (0.50,-1.50);\fill (0.50,-0.60) circle (1.6pt) (0.50,-1.50) circle (1.6pt);
\draw[cmp] (0.86,-1.20) -- (0.86,-2.70);\fill (0.86,-1.20) circle (1.6pt) (0.86,-2.70) circle (1.6pt);
\draw[cmp] (0.86,-0.30) -- (0.86,-0.90);\fill (0.86,-0.30) circle (1.6pt) (0.86,-0.90) circle (1.6pt);
\draw[cmp] (1.22,-1.80) -- (1.22,-3.30);\fill (1.22,-1.80) circle (1.6pt) (1.22,-3.30) circle (1.6pt);
\draw[cmp] (1.80,-2.70) -- (1.80,-3.60);\fill (1.80,-2.70) circle (1.6pt) (1.80,-3.60) circle (1.6pt);
\draw[cmp] (1.80,-1.20) -- (1.80,-1.80);\fill (1.80,-1.20) circle (1.6pt) (1.80,-1.80) circle (1.6pt);
\draw[cmp] (2.16,-1.50) -- (2.16,-3.30);\fill (2.16,-1.50) circle (1.6pt) (2.16,-3.30) circle (1.6pt);
\draw[cmp] (2.52,-2.40) -- (2.52,-3.00);\fill (2.52,-2.40) circle (1.6pt) (2.52,-3.00) circle (1.6pt);
\draw[cmp] (3.10,-3.30) -- (3.10,-3.60);\fill (3.10,-3.30) circle (1.6pt) (3.10,-3.60) circle (1.6pt);
\draw[cmp] (3.10,-1.50) -- (3.10,-2.70);\fill (3.10,-1.50) circle (1.6pt) (3.10,-2.70) circle (1.6pt);
\draw[cmp] (3.68,-2.10) -- (3.68,-3.30);\fill (3.68,-2.10) circle (1.6pt) (3.68,-3.30) circle (1.6pt);
\draw[cmp] (4.04,0.00) -- (4.04,-2.70);\fill (4.04,0.00) circle (1.6pt) (4.04,-2.70) circle (1.6pt);
\draw[cmp] (4.62,-2.70) -- (4.62,-3.30);\fill (4.62,-2.70) circle (1.6pt) (4.62,-3.30) circle (1.6pt);
\draw[cmp] (4.62,-0.30) -- (4.62,-2.10);\fill (4.62,-0.30) circle (1.6pt) (4.62,-2.10) circle (1.6pt);
\draw[cmp] (5.20,-2.70) -- (5.20,-3.00);\fill (5.20,-2.70) circle (1.6pt) (5.20,-3.00) circle (1.6pt);
\draw[cmp] (5.20,0.00) -- (5.20,-2.10);\fill (5.20,0.00) circle (1.6pt) (5.20,-2.10) circle (1.6pt);
\draw[cmp] (5.56,-0.90) -- (5.56,-3.30);\fill (5.56,-0.90) circle (1.6pt) (5.56,-3.30) circle (1.6pt);
\draw[cmp] (6.14,-0.60) -- (6.14,-0.90);\fill (6.14,-0.60) circle (1.6pt) (6.14,-0.90) circle (1.6pt);
\draw[cmp] (6.14,-2.10) -- (6.14,-2.70);\fill (6.14,-2.10) circle (1.6pt) (6.14,-2.70) circle (1.6pt);
\draw[cmp] (6.72,-0.90) -- (6.72,-2.70);\fill (6.72,-0.90) circle (1.6pt) (6.72,-2.70) circle (1.6pt);
\draw[cmp] (7.08,-0.60) -- (7.08,-3.00);\fill (7.08,-0.60) circle (1.6pt) (7.08,-3.00) circle (1.6pt);
\draw[cmp] (7.66,-2.70) -- (7.66,-3.00);\fill (7.66,-2.70) circle (1.6pt) (7.66,-3.00) circle (1.6pt);
\draw[cmp] (7.66,-0.90) -- (7.66,-2.40);\fill (7.66,-0.90) circle (1.6pt) (7.66,-2.40) circle (1.6pt);
\draw[cmp] (8.24,-1.50) -- (8.24,-2.70);\fill (8.24,-1.50) circle (1.6pt) (8.24,-2.70) circle (1.6pt);
\draw[cmp] (8.60,-1.20) -- (8.60,-3.00);\fill (8.60,-1.20) circle (1.6pt) (8.60,-3.00) circle (1.6pt);
\draw[cmp] (8.96,-1.80) -- (8.96,-2.40);\fill (8.96,-1.80) circle (1.6pt) (8.96,-2.40) circle (1.6pt);
\draw[cmp] (9.54,-2.40) -- (9.54,-2.70);\fill (9.54,-2.40) circle (1.6pt) (9.54,-2.70) circle (1.6pt);
\draw[cmp] (10.12,-2.40) -- (10.12,-3.60);\fill (10.12,-2.40) circle (1.6pt) (10.12,-3.60) circle (1.6pt);
\node[left,font=\scriptsize] at (0,0.00) {0};
\node[left,font=\scriptsize] at (0,-0.30) {1};
\node[left,font=\scriptsize] at (0,-0.60) {2};
\node[left,font=\scriptsize] at (0,-0.90) {3};
\node[left,font=\scriptsize] at (0,-1.20) {4};
\node[left,font=\scriptsize] at (0,-1.50) {5};
\node[left,font=\scriptsize] at (0,-1.80) {6};
\node[left,font=\scriptsize] at (0,-2.10) {7};
\node[left,font=\scriptsize] at (0,-2.40) {8};
\node[left,font=\scriptsize] at (0,-2.70) {9};
\node[left,font=\scriptsize] at (0,-3.00) {10};
\node[left,font=\scriptsize] at (0,-3.30) {11};
\node[left,font=\scriptsize] at (0,-3.60) {12};
\node[right,font=\scriptsize] at (10.70,-2.70) {top};
\node[right,font=\scriptsize] at (10.70,-3.00) {top};
\node[right,font=\scriptsize] at (10.70,-3.30) {top};
\node[right,font=\scriptsize] at (10.70,-3.60) {top};
\end{tikzpicture}
\caption{The $(4,13)$-selector with 29 comparators of Appendix~\ref{app:networks}. The 4 largest values end on the lines marked ``top''.}
\label{fig:app4_13}
\end{figure}

\begin{figure}[ht]
\centering
\begin{tikzpicture}[wire/.style={line width=0.4pt},cmp/.style={line width=0.7pt}]
\draw[wire] (0,0.00) -- (12.22,0.00);
\draw[wire] (0,-0.30) -- (12.22,-0.30);
\draw[wire] (0,-0.60) -- (12.22,-0.60);
\draw[wire] (0,-0.90) -- (12.22,-0.90);
\draw[wire] (0,-1.20) -- (12.22,-1.20);
\draw[wire] (0,-1.50) -- (12.22,-1.50);
\draw[wire] (0,-1.80) -- (12.22,-1.80);
\draw[wire] (0,-2.10) -- (12.22,-2.10);
\draw[wire] (0,-2.40) -- (12.22,-2.40);
\draw[wire] (0,-2.70) -- (12.22,-2.70);
\draw[wire] (0,-3.00) -- (12.22,-3.00);
\draw[wire] (0,-3.30) -- (12.22,-3.30);
\draw[wire] (0,-3.60) -- (12.22,-3.60);
\draw[wire] (0,-3.90) -- (12.22,-3.90);
\draw[cmp] (0.50,-2.70) -- (0.50,-3.00);\fill (0.50,-2.70) circle (1.6pt) (0.50,-3.00) circle (1.6pt);
\draw[cmp] (0.50,-0.90) -- (0.50,-1.80);\fill (0.50,-0.90) circle (1.6pt) (0.50,-1.80) circle (1.6pt);
\draw[cmp] (0.86,-2.40) -- (0.86,-3.30);\fill (0.86,-2.40) circle (1.6pt) (0.86,-3.30) circle (1.6pt);
\draw[cmp] (0.86,0.00) -- (0.86,-2.10);\fill (0.86,0.00) circle (1.6pt) (0.86,-2.10) circle (1.6pt);
\draw[cmp] (1.22,-1.20) -- (1.22,-3.60);\fill (1.22,-1.20) circle (1.6pt) (1.22,-3.60) circle (1.6pt);
\draw[cmp] (1.58,-0.60) -- (1.58,-1.50);\fill (1.58,-0.60) circle (1.6pt) (1.58,-1.50) circle (1.6pt);
\draw[cmp] (2.16,-1.80) -- (2.16,-3.00);\fill (2.16,-1.80) circle (1.6pt) (2.16,-3.00) circle (1.6pt);
\draw[cmp] (2.52,-2.10) -- (2.52,-3.30);\fill (2.52,-2.10) circle (1.6pt) (2.52,-3.30) circle (1.6pt);
\draw[cmp] (2.88,0.00) -- (2.88,-2.40);\fill (2.88,0.00) circle (1.6pt) (2.88,-2.40) circle (1.6pt);
\draw[cmp] (3.24,-0.90) -- (3.24,-2.70);\fill (3.24,-0.90) circle (1.6pt) (3.24,-2.70) circle (1.6pt);
\draw[cmp] (3.82,-3.00) -- (3.82,-3.30);\fill (3.82,-3.00) circle (1.6pt) (3.82,-3.30) circle (1.6pt);
\draw[cmp] (3.82,-1.80) -- (3.82,-2.70);\fill (3.82,-1.80) circle (1.6pt) (3.82,-2.70) circle (1.6pt);
\draw[cmp] (4.18,-2.10) -- (4.18,-2.40);\fill (4.18,-2.10) circle (1.6pt) (4.18,-2.40) circle (1.6pt);
\draw[cmp] (4.76,-3.00) -- (4.76,-3.90);\fill (4.76,-3.00) circle (1.6pt) (4.76,-3.90) circle (1.6pt);
\draw[cmp] (4.76,-2.40) -- (4.76,-2.70);\fill (4.76,-2.40) circle (1.6pt) (4.76,-2.70) circle (1.6pt);
\draw[cmp] (5.34,-3.60) -- (5.34,-3.90);\fill (5.34,-3.60) circle (1.6pt) (5.34,-3.90) circle (1.6pt);
\draw[cmp] (5.92,-0.30) -- (5.92,-3.60);\fill (5.92,-0.30) circle (1.6pt) (5.92,-3.60) circle (1.6pt);
\draw[cmp] (6.28,-3.30) -- (6.28,-3.90);\fill (6.28,-3.30) circle (1.6pt) (6.28,-3.90) circle (1.6pt);
\draw[cmp] (6.86,-1.50) -- (6.86,-3.60);\fill (6.86,-1.50) circle (1.6pt) (6.86,-3.60) circle (1.6pt);
\draw[cmp] (6.86,-0.30) -- (6.86,-0.60);\fill (6.86,-0.30) circle (1.6pt) (6.86,-0.60) circle (1.6pt);
\draw[cmp] (7.44,-0.60) -- (7.44,-1.50);\fill (7.44,-0.60) circle (1.6pt) (7.44,-1.50) circle (1.6pt);
\draw[cmp] (7.44,-2.70) -- (7.44,-3.60);\fill (7.44,-2.70) circle (1.6pt) (7.44,-3.60) circle (1.6pt);
\draw[cmp] (8.02,-1.20) -- (8.02,-2.70);\fill (8.02,-1.20) circle (1.6pt) (8.02,-2.70) circle (1.6pt);
\draw[cmp] (8.02,-0.60) -- (8.02,-0.90);\fill (8.02,-0.60) circle (1.6pt) (8.02,-0.90) circle (1.6pt);
\draw[cmp] (8.38,-1.50) -- (8.38,-2.40);\fill (8.38,-1.50) circle (1.6pt) (8.38,-2.40) circle (1.6pt);
\draw[cmp] (8.96,-2.70) -- (8.96,-3.30);\fill (8.96,-2.70) circle (1.6pt) (8.96,-3.30) circle (1.6pt);
\draw[cmp] (8.96,0.00) -- (8.96,-0.90);\fill (8.96,0.00) circle (1.6pt) (8.96,-0.90) circle (1.6pt);
\draw[cmp] (9.54,-2.10) -- (9.54,-2.70);\fill (9.54,-2.10) circle (1.6pt) (9.54,-2.70) circle (1.6pt);
\draw[cmp] (9.90,-0.90) -- (9.90,-3.30);\fill (9.90,-0.90) circle (1.6pt) (9.90,-3.30) circle (1.6pt);
\draw[cmp] (10.48,-2.40) -- (10.48,-2.70);\fill (10.48,-2.40) circle (1.6pt) (10.48,-2.70) circle (1.6pt);
\draw[cmp] (11.06,-2.70) -- (11.06,-3.00);\fill (11.06,-2.70) circle (1.6pt) (11.06,-3.00) circle (1.6pt);
\draw[cmp] (11.64,-1.80) -- (11.64,-3.00);\fill (11.64,-1.80) circle (1.6pt) (11.64,-3.00) circle (1.6pt);
\node[left,font=\scriptsize] at (0,0.00) {0};
\node[left,font=\scriptsize] at (0,-0.30) {1};
\node[left,font=\scriptsize] at (0,-0.60) {2};
\node[left,font=\scriptsize] at (0,-0.90) {3};
\node[left,font=\scriptsize] at (0,-1.20) {4};
\node[left,font=\scriptsize] at (0,-1.50) {5};
\node[left,font=\scriptsize] at (0,-1.80) {6};
\node[left,font=\scriptsize] at (0,-2.10) {7};
\node[left,font=\scriptsize] at (0,-2.40) {8};
\node[left,font=\scriptsize] at (0,-2.70) {9};
\node[left,font=\scriptsize] at (0,-3.00) {10};
\node[left,font=\scriptsize] at (0,-3.30) {11};
\node[left,font=\scriptsize] at (0,-3.60) {12};
\node[left,font=\scriptsize] at (0,-3.90) {13};
\node[right,font=\scriptsize] at (12.22,-3.00) {top};
\node[right,font=\scriptsize] at (12.22,-3.30) {top};
\node[right,font=\scriptsize] at (12.22,-3.60) {top};
\node[right,font=\scriptsize] at (12.22,-3.90) {top};
\end{tikzpicture}
\caption{The $(4,14)$-selector with 32 comparators of Appendix~\ref{app:networks}. The 4 largest values end on the lines marked ``top''.}
\label{fig:app4_14}
\end{figure}
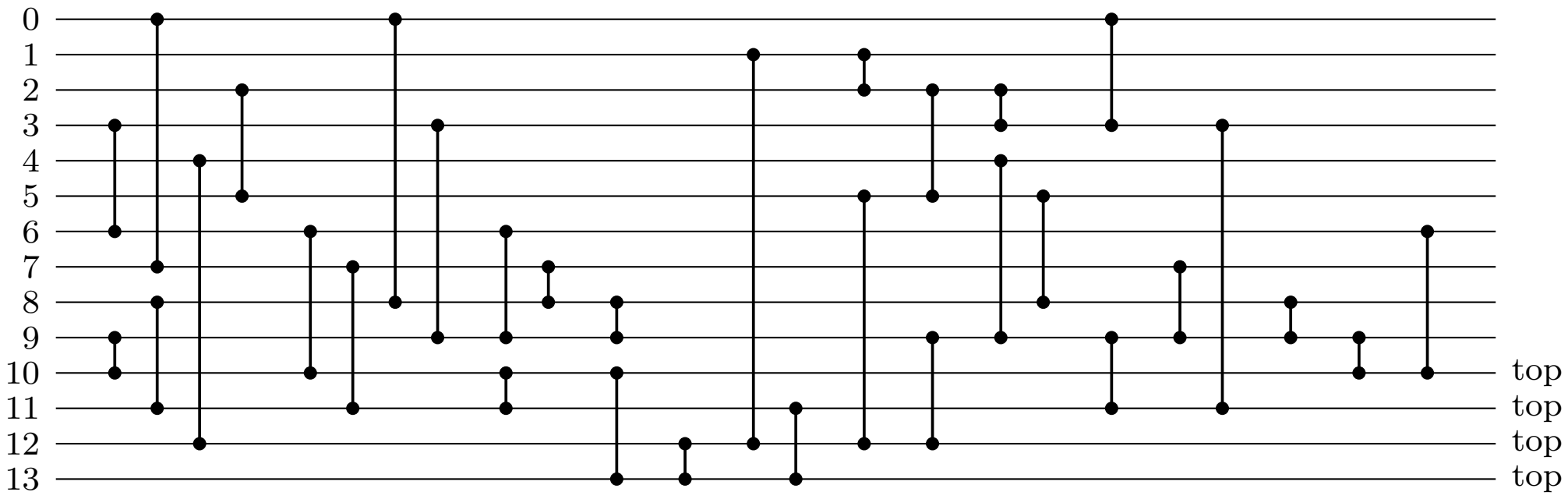

\begin{figure}[ht]
\centering
\begin{tikzpicture}[wire/.style={line width=0.4pt},cmp/.style={line width=0.7pt}]
\draw[wire] (0,0.00) -- (12.66,0.00);
\draw[wire] (0,-0.30) -- (12.66,-0.30);
\draw[wire] (0,-0.60) -- (12.66,-0.60);
\draw[wire] (0,-0.90) -- (12.66,-0.90);
\draw[wire] (0,-1.20) -- (12.66,-1.20);
\draw[wire] (0,-1.50) -- (12.66,-1.50);
\draw[wire] (0,-1.80) -- (12.66,-1.80);
\draw[wire] (0,-2.10) -- (12.66,-2.10);
\draw[wire] (0,-2.40) -- (12.66,-2.40);
\draw[wire] (0,-2.70) -- (12.66,-2.70);
\draw[wire] (0,-3.00) -- (12.66,-3.00);
\draw[wire] (0,-3.30) -- (12.66,-3.30);
\draw[wire] (0,-3.60) -- (12.66,-3.60);
\draw[wire] (0,-3.90) -- (12.66,-3.90);
\draw[cmp] (0.50,-3.60) -- (0.50,-3.90);\fill (0.50,-3.60) circle (1.6pt) (0.50,-3.90) circle (1.6pt);
\draw[cmp] (0.50,0.00) -- (0.50,-0.30);\fill (0.50,0.00) circle (1.6pt) (0.50,-0.30) circle (1.6pt);
\draw[cmp] (0.50,-0.60) -- (0.50,-0.90);\fill (0.50,-0.60) circle (1.6pt) (0.50,-0.90) circle (1.6pt);
\draw[cmp] (0.50,-1.20) -- (0.50,-1.50);\fill (0.50,-1.20) circle (1.6pt) (0.50,-1.50) circle (1.6pt);
\draw[cmp] (0.50,-1.80) -- (0.50,-2.10);\fill (0.50,-1.80) circle (1.6pt) (0.50,-2.10) circle (1.6pt);
\draw[cmp] (0.50,-2.40) -- (0.50,-2.70);\fill (0.50,-2.40) circle (1.6pt) (0.50,-2.70) circle (1.6pt);
\draw[cmp] (1.08,0.00) -- (1.08,-3.60);\fill (1.08,0.00) circle (1.6pt) (1.08,-3.60) circle (1.6pt);
\draw[cmp] (1.44,-0.30) -- (1.44,-0.90);\fill (1.44,-0.30) circle (1.6pt) (1.44,-0.90) circle (1.6pt);
\draw[cmp] (1.44,-1.20) -- (1.44,-1.80);\fill (1.44,-1.20) circle (1.6pt) (1.44,-1.80) circle (1.6pt);
\draw[cmp] (1.80,-1.50) -- (1.80,-2.70);\fill (1.80,-1.50) circle (1.6pt) (1.80,-2.70) circle (1.6pt);
\draw[cmp] (2.38,-0.60) -- (2.38,-3.60);\fill (2.38,-0.60) circle (1.6pt) (2.38,-3.60) circle (1.6pt);
\draw[cmp] (2.74,-1.80) -- (2.74,-2.40);\fill (2.74,-1.80) circle (1.6pt) (2.74,-2.40) circle (1.6pt);
\draw[cmp] (3.32,0.00) -- (3.32,-0.60);\fill (3.32,0.00) circle (1.6pt) (3.32,-0.60) circle (1.6pt);
\draw[cmp] (3.32,-1.20) -- (3.32,-3.60);\fill (3.32,-1.20) circle (1.6pt) (3.32,-3.60) circle (1.6pt);
\draw[cmp] (3.90,-0.60) -- (3.90,-2.40);\fill (3.90,-0.60) circle (1.6pt) (3.90,-2.40) circle (1.6pt);
\draw[cmp] (4.26,-1.80) -- (4.26,-3.60);\fill (4.26,-1.80) circle (1.6pt) (4.26,-3.60) circle (1.6pt);
\draw[cmp] (4.84,-3.00) -- (4.84,-3.60);\fill (4.84,-3.00) circle (1.6pt) (4.84,-3.60) circle (1.6pt);
\draw[cmp] (5.20,-2.40) -- (5.20,-3.30);\fill (5.20,-2.40) circle (1.6pt) (5.20,-3.30) circle (1.6pt);
\draw[cmp] (5.78,-2.40) -- (5.78,-3.00);\fill (5.78,-2.40) circle (1.6pt) (5.78,-3.00) circle (1.6pt);
\draw[cmp] (5.78,-3.30) -- (5.78,-3.90);\fill (5.78,-3.30) circle (1.6pt) (5.78,-3.90) circle (1.6pt);
\draw[cmp] (6.14,-2.10) -- (6.14,-3.60);\fill (6.14,-2.10) circle (1.6pt) (6.14,-3.60) circle (1.6pt);
\draw[cmp] (6.72,-0.90) -- (6.72,-3.90);\fill (6.72,-0.90) circle (1.6pt) (6.72,-3.90) circle (1.6pt);
\draw[cmp] (7.08,-2.70) -- (7.08,-3.60);\fill (7.08,-2.70) circle (1.6pt) (7.08,-3.60) circle (1.6pt);
\draw[cmp] (7.66,-0.90) -- (7.66,-2.10);\fill (7.66,-0.90) circle (1.6pt) (7.66,-2.10) circle (1.6pt);
\draw[cmp] (8.24,-0.90) -- (8.24,-1.50);\fill (8.24,-0.90) circle (1.6pt) (8.24,-1.50) circle (1.6pt);
\draw[cmp] (8.82,-1.50) -- (8.82,-3.00);\fill (8.82,-1.50) circle (1.6pt) (8.82,-3.00) circle (1.6pt);
\draw[cmp] (9.40,-0.30) -- (9.40,-1.50);\fill (9.40,-0.30) circle (1.6pt) (9.40,-1.50) circle (1.6pt);
\draw[cmp] (9.98,-1.50) -- (9.98,-2.70);\fill (9.98,-1.50) circle (1.6pt) (9.98,-2.70) circle (1.6pt);
\draw[cmp] (10.56,-1.50) -- (10.56,-3.30);\fill (10.56,-1.50) circle (1.6pt) (10.56,-3.30) circle (1.6pt);
\draw[cmp] (10.92,-2.10) -- (10.92,-2.70);\fill (10.92,-2.10) circle (1.6pt) (10.92,-2.70) circle (1.6pt);
\draw[cmp] (11.50,-3.00) -- (11.50,-3.30);\fill (11.50,-3.00) circle (1.6pt) (11.50,-3.30) circle (1.6pt);
\draw[cmp] (12.08,-2.10) -- (12.08,-3.00);\fill (12.08,-2.10) circle (1.6pt) (12.08,-3.00) circle (1.6pt);
\node[left,font=\scriptsize] at (0,0.00) {0};
\node[left,font=\scriptsize] at (0,-0.30) {1};
\node[left,font=\scriptsize] at (0,-0.60) {2};
\node[left,font=\scriptsize] at (0,-0.90) {3};
\node[left,font=\scriptsize] at (0,-1.20) {4};
\node[left,font=\scriptsize] at (0,-1.50) {5};
\node[left,font=\scriptsize] at (0,-1.80) {6};
\node[left,font=\scriptsize] at (0,-2.10) {7};
\node[left,font=\scriptsize] at (0,-2.40) {8};
\node[left,font=\scriptsize] at (0,-2.70) {9};
\node[left,font=\scriptsize] at (0,-3.00) {10};
\node[left,font=\scriptsize] at (0,-3.30) {11};
\node[left,font=\scriptsize] at (0,-3.60) {12};
\node[left,font=\scriptsize] at (0,-3.90) {13};
\node[right,font=\scriptsize] at (12.66,-2.70) {top};
\node[right,font=\scriptsize] at (12.66,-3.00) {top};
\node[right,font=\scriptsize] at (12.66,-3.30) {top};
\node[right,font=\scriptsize] at (12.66,-3.60) {top};
\node[right,font=\scriptsize] at (12.66,-3.90) {top};
\end{tikzpicture}
\caption{The $(5,14)$-selector with 32 comparators of Appendix~\ref{app:networks}. The 5 largest values end on the lines marked ``top''.}
\label{fig:app5_14}
\end{figure}
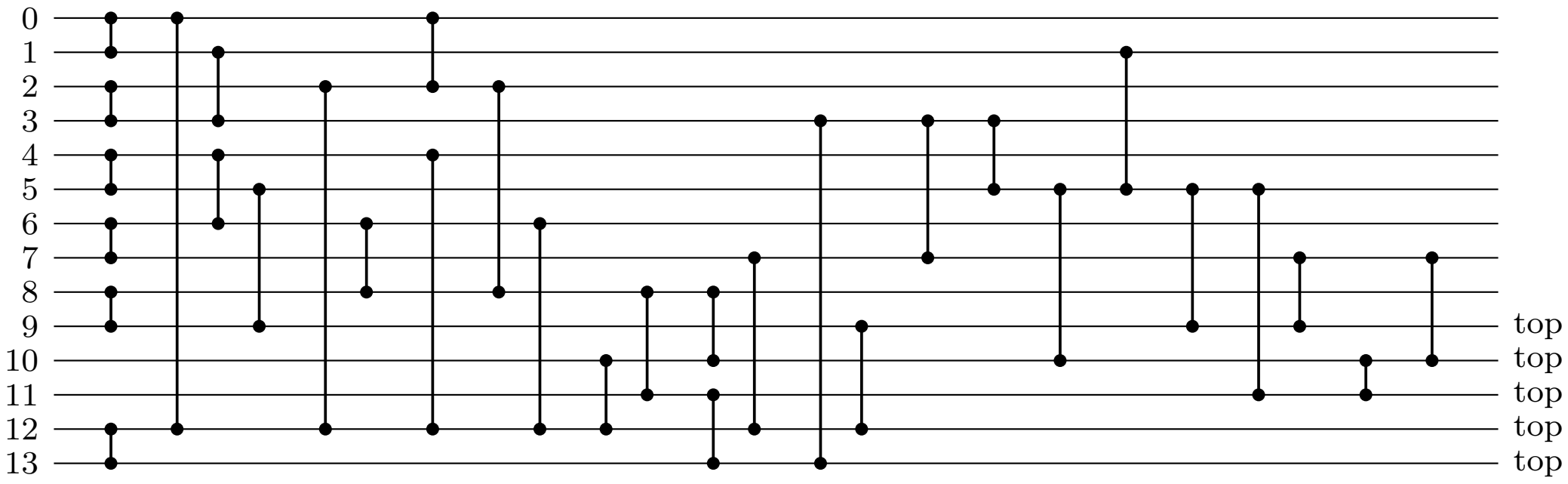